\documentclass[a4paper,11pt]{article}
\usepackage{jcappub}
\usepackage{graphicx}
\usepackage{amsmath}
\usepackage{amssymb}
\usepackage{bm}
\usepackage{booktabs}
\usepackage[section]{placeins}

\title{The History of Entropy: \\
Primordial Black Hole Mischief?}

\author[a,b]{Shahed Shayan Arani}
\emailAdd{sshayanarani@ucsd.edu}
\author[a,b]{George M. Fuller}
\author[c]{Yong-Zhong Qian}

\affiliation[a]{Department of Physics, University of California San Diego, La Jolla, CA 92093, USA}
\affiliation[b]{Center for Dark Cosmology and Gravitation, University of California, San Diego, La Jolla, CA 92093-0319}
\affiliation[c]{School of Physics and Astronomy, University of Minnesota, Minneapolis, MN 55455, USA}

\abstract{
The origin and evolution of the entropy of our Universe is a mystery. The entropy per baryon in photons is measured independently at two widely separated epochs:  
(1) At temperature $T \approx 0.1$~MeV via the primordial deuterium abundance emerging from Big Bang Nucleosynthesis (BBN); and (2) At $T\approx 0.2$~eV via the amplitudes of the acoustic peaks in the Cosmic Microwave Background (CMB). Both methods yield an entropy per baryon in photons $s_0 \simeq 5.9\times10^{9}\,k_{\rm B}$, where $k_{\rm B}$ is Boltzmann's constant. An assumed symmetry of homogeneity and isotropy for the universe dictates that the total entropy in any co-moving spacelike volume is fixed, at least up to sources of {\it timelike} heat flow. Given a total entropy emerging from an inflationary reheating epoch, any additional timelike entropy-generating processes in the early universe must add to this initial inventory to produce a total entropy that is equivalent to $s_0$ in photons by $T\sim 1$~MeV. We explore entropy history scenarios in which post-inflation entropy addition stems from a population of evaporating primordial black holes (PBHs) with initial masses in the range $\sim 5\times10^{5}\text{--}5\times10^{8}\,$~g. PBHs with these masses evaporate between the Electroweak (EW) transition and BBN. Our calculations show a degeneracy between the initial PBH mass-energy density fraction $\beta$ and an initial post-inflation entropy fraction $\alpha$, and that for a range of parameters, a transient but protracted PBH mass-dominated regime is allowed. These PBH-dominated epochs source stochastic gravitational waves that may influence neutrino decoupling and BBN. We find that current limits from Planck ($\Delta N_{\text{eff}} \le 0.2$) constrain the initial entropy fraction to $\alpha \gtrsim 2\times10^{-4}$ at $M_i = 5\times10^{5}$~g, relaxing to $\alpha \gtrsim 5\times10^{-5}$ at $M_i = 5\times10^{8}$~g, and next-generation CMB experiments such as the Simons Observatory ($\Delta N_{\text{eff}} \le 0.045$) would tighten this lower bound on $\alpha$ by about $30\%$. Nevertheless, our calculations show allowed ranges of parameters where the Quantum Chromodynamics (QCD) epoch (chiral symmetry breaking and quark confinement) would be matter-dominated with an entropy that could be orders of magnitude lower than in the standard cosmological scenario (down to $\sim 6\times10^{5}\,k_{\rm B}$, corresponding to $\alpha \simeq 5\times10^{-5}$ at $M_i \simeq 5\times10^{8}$~g). This has potential implications for models for heavier PBH formation. We discuss how knowledge of the origin of the baryon number, the dark matter, or a better understanding of stochastic gravitational wave generation, the QCD transition, and neutrino decoupling associated with BBN, could further constrain these scenarios. Together, our results demonstrate that non-standard thermal histories prior to BBN can depart substantially from the standard inflation-only paradigm without violating existing bounds, turning upcoming CMB, primordial light-element abundance, and gravitational-wave observations into direct probes of the origin and evolution of the entropy of the universe. 
}

\begin{document}
\maketitle

\section{Introduction}
There is a deep connection between gravitation (spacetime) and entropy. However, much remains unknown about this relationship, especially in the quantum realm. We do not know the evolutionary history of entropy, though there could be entropy sources. These sources include the out-of-equilibrium decay of particles, first order vacuum phase transitions, and essentially gravitational sources like black hole Hawking evaporation.

In this work, we explore possible entropy evolution scenarios in the early universe when we posit a population of primordial black holes (PBHs) that evaporate away through Hawking radiation. By confining our study to the epoch of the early universe between the Electroweak (EW) transition and big bang nucleosynthesis (BBN) we can employ classical gravitation for the large scale evolution of spacetime. We can also rely on semi-classical Hawking evaporation physics to give a good approximation to, or more accurately, an approximate lower limit to the entropy added by {evaporating} PBHs. 

Further, we restrict our discussion to Friedmann-Lema\^{\i}tre-Robertson-Walker (FLRW) spacetime and its assumed {fundamental} symmetry of homogeneity and isotropy for the distribution of mass-energy on spacelike hypersurfaces at a given epoch. These specifications enable us to exploit the {\it measured} entropy per baryon in photons, from BBN and the cosmic microwave background (CMB) anisotropies, and place broad constraints on the masses and energy density contributions of PBHs. Also, the assumed spacetime symmetry allows us to associate a {\it thermal} (i.e., temperature) history with our calculated entropy histories.    

PBH formation in a radiation-dominated early universe is not inevitable, but it is eminently plausible, with many proposed formation channels. Indeed, it was recognized early on that PBHs can form in the early universe from the collapse of primordial overdensities. This possibility was first suggested by Zel'dovich \& Novikov
\cite{Zeldovich1967} and independently by Hawking \cite{Hawking1971}, Carr \& Hawking \cite{CarrHawking1974}, and Carr \cite{Carr1975}. Of course, the appearance of any fluctuation in mass-energy density breaks the assumed symmetry of homogeneity and isotropy of FLRW spacetime. We will therefore assume that, whenever PBHs form, they are numerous enough or small enough in mass that we can still calculate the large scale expansion history of the universe with the FLRW Friedmann equation.  

A PBH that forms during radiation domination
obviously can have {\it at most} the mass inside the causal horizon at that epoch. In radiation-dominated epochs the mass-energy inside the causal horizon is
$M_{\rm hor}\propto T^{-2}$, where $T$ is the temperature. Consequently, PBH masses could span many orders of magnitude, perhaps reflecting a range of temperature regimes where they are formed. 
In our calculations, we will assume that the PBHs are numerous inside the causal horizon and uniformly distributed. 
These calculations demonstrate that there could be epochs where PBH mass dominates the mass-energy, producing an early matter-dominated regime. Matter-domination ends when the PBHs evaporate and the universe returns to a radiation-dominated evolution. 

If the evolving entropy reaches the expected value well before the neutrino decoupling and BBN epoch, we might be tempted to conclude that there would be no surviving signatures of the post-inflation entropy sources. There are two caveats to this conjecture, each of which could be significant for future observational capabilities and probes.

First, neutrino decoupling and BBN are long-lasting processes, occurring more or less concurrently, and spanning hundreds of Hubble times between temperatures $T\sim 10\,{\rm MeV}$ and $T\sim 0.1\,{\rm MeV}$ \cite{Grohsetal2016}. Any alteration in the time-temperature-scale factor relation relative to the standard model can alter neutrino decoupling and BBN. For example, the neutron-to-proton ratio, a key determinant of BBN light element abundance yields, evolves in this epoch via charged current weak interaction processes. The rates of these weak interaction processes are slowing down dramatically during the neutrino decoupling time frame. The consequence is that the BBN observables, including $N_{\rm eff}$ and the helium and deuterium abundances, emerging from non-equilibrium processes may, in effect, encode deviations from constant entropy occurring during the extended decoupling regime. Next generation CMB experiments (e.g., Simons Observatory), coupled with 30-m class telescopes and anticipated laboratory neutrino experiments will provide independent high-precision measurements of the same underlying physical parameters. Any resulting discrepancies could reveal the ``fingerprints'' of beyond standard model (BSM) physics, including PBH evaporation~\cite{Aranietal2026,BondFullerGrohsMeyer}.


Second, altering the entropy and thermal evolution history of the early universe could have consequences for the elementary particle physics in play at various epochs. For example, how might EW symmetry breaking at $T\sim 100\,{\rm GeV}$ or chiral symmetry breaking at the QCD epoch at $T\sim 150\,{\rm MeV}$ be different if they occur at an entropy considerably lower than what the standard picture of very early inflation-only entropy generation would suggest? What if the QCD transition (quark confinement and chiral symmetry breaking) occurs in a transient epoch of matter-domination? Altering QCD epoch physics could have consequences for PBH formation and for nano-Hertz frequency scale gravitational radiation \cite{takhistov}, as well as for BBN.

Indeed, gravitational wave (GW) observations can provide new channels for constraining the evolutionary history of the early universe. Observing the B-mode anisotropies in next generation CMB experiments, tantamount to detecting fossil gravitational radiation, could cinch the inflationary paradigm. Potentially, this could provide insights into the inflaton potential, how entropy was generated during inflation, and the prospects for PBH production. Furthermore, a PBH-dominated era, and its abrupt end, source a stochastic gravitational wave background through the Poisson fluctuations of a discrete black hole mass distribution \cite{Papanikolaou2021,Inomata2019,Domenech2021}. In principle, this could leave a detectable gravitational radiation signature on $N_{\rm eff}$~\cite{CapriniFigueroa2018}. PBH domination also could leave relic dark radiation or a superheavy dark matter component \cite{HooperKrnjaicMcDermott2019}.

There are many issues to confront if an early inflation event did not produce all the observed entropy per baryon. One of these is simply that we do not know where the baryon number is created. We do know that many of the proposed sites for baryogenesis are challenged in making a baryon content large enough to survive subsequent dilution via BSM physics-based entropy generation and yet still provide the observed entropy per baryon. That may turn out to be a significant constraint on post-inflation entropy generation. Knowing the mechanism of net baryon number production, and the epoch in which it is produced, may provide a significant avenue for constraint on entropy and dilution history. Although we are agnostic about specific baryon number generation mechanisms, our numerical study gives a framework for using these to constrain ideas about post-inflation entropy sources. 

We note that PBHs themselves may provide a channel for baryogenesis \cite{Barrow1991,HooperKrnjaic2021}. 
For example,  Barrow et al.~\cite{Barrow1991} and more recently Hooper \& Krnjaic \cite{HooperKrnjaic2021} have estimated the baryon asymmetry that the PBH Hawking emission process could produce. 

In a parallel and similar way, some dark matter production mechanisms are challenged in providing a large enough dark matter particle content to meet the current dark matter relic density inferred from observation. Any post-inflation entropy generation-induced dilution could make this problem worse. As in the baryon number case, we will ignore the dark matter dilution problem while highlighting its relationship to specific dark matter candidate models. Note that PBHs that are much more massive than the ones considered here could be a dark matter constituent. 


Our numerical calculations reveal that non-standard thermal histories prior to BBN can depart substantially from the standard inflation-only picture without violating existing cosmological bounds. With PBH Hawking evaporation injecting entropy, there is a degeneracy between the initial post-inflation entropy fraction $\alpha$ and the initial PBH mass-energy density fraction $\beta$. Across the $5\times10^5$--$5\times10^8$~g mass window, we find viable parameter space in which several e-folds of transient PBH domination occur, allowing the QCD transition to take place at an entropy orders of magnitude below the standard cosmological value. Current Planck $\Delta N_{\rm eff}$ limits on the stochastic gravitational waves sourced by these epochs constrain the initial entropy fraction to $\alpha\gtrsim2\times10^{-4}$ at the low-mass end of this window, relaxing to $\alpha\gtrsim5\times10^{-5}$ at the high-mass end, and next-generation CMB experiments such as the Simons Observatory would tighten this lower bound on $\alpha$ by about $30\%$.

In what follows, Section~\ref{sec:E&C} reviews entropy evolution in FLRW cosmology and Section~\ref{sec:EGC} details our coupled PBH-radiation calculations. Section~\ref{sec:OR} presents our main parameter-space contours and entropy evolution, Section~\ref{sec:D} discusses implications for the QCD transition, BBN, neutrino decoupling, and gravitational waves, and Section~\ref{sec:C} summarizes our conclusions.

\section{Entropy and Cosmology}
\label{sec:E&C}

The FLRW metric with spacetime coordinates $(t, r, \theta, \varphi)$ has line element
\begin{equation}
ds^2 = -dt^2 + a^2\left( t\right)\,{\left\{ {{dr^2 }\over{1-k\,r^2 }}+ r^2 d\theta^2 + r^2 {\sin^2\theta}\, d\varphi^2\right\}},
\label{FLRW}
\end{equation}
where the scale factor, $a\left( t\right)$, is purely a function of the FLRW timelike coordinate $t$. Here $k$ is the curvature parameter, $-1,0,+1$, which, in a Newtonian sub-horizon scale limit, is proportional to the negative of the conserved total mechanical energy (gravitational potential energy plus kinetic energy) on any co-moving 2-sphere. Observations strongly suggest $k=0$ and that is what we will assume here. If we know the mass-energy density $\rho\left( t\right)$ we can solve for the dynamical evolution of the universe with the Friedmann equation
\begin{equation}
H\left(t\right) = {{ {\dot{a}}}\over{ a}} = {\left({{8 \pi }\over{ 3}} \right)^{1/2}}\,{{\rho^{1/2} }\over{m_{\rm Pl} }},
\label{H}
\end{equation}
where $H$ is the Hubble parameter, $m_{\rm Pl} \approx 1.22\times{10}^{22}\,{\rm MeV}$ is the Planck mass (Newton's constant $G\equiv 1/m_{\rm Pl}^2$), and ${\dot{a}} \equiv da/dt$.

Consider a co-moving 2-spherical surface in a spacetime described by the FLRW metric. The assumption of homogeneity and isotropy on any spacelike hypersurface $t={\rm constant}$ means that there cannot be any spacelike heat flow. The symmetry does not preclude a {\it timelike} heat flow, for example, from a homogeneous and isotropic source. A uniform distribution of numerous decaying particles or evaporating PBHs would approximate such a source. 

In the absence of timelike heat sources, a co-moving 2-sphere would possess a fixed total entropy ${\cal{S}}_{\rm tot}$. That total entropy can be expressed as the product of an entropy per proper (spacelike) volume $S$ and a spacelike co-moving volume ${\cal{V}}$
\begin{equation}
{\cal{S}}_{\rm tot} = S\cdot{\cal{V}} = S\cdot\left( R\,a^3\right) = S\cdot{\left( {{a^3}\over{ n^0_{\rm b}\,a_0^3}} \right)} \equiv s,
\label{entropy}
\end{equation}
where $R$ is an arbitrary co-moving constant. We normalize our co-moving entropy by choosing $R=(n^0_{\rm b}\,a_0^3)^{-1}$, with $n^0_{\rm b}$ the proper baryon number density at an epoch $a=a_0$ of low enough temperature {below which} no further baryon number generation occurs. Our subsequent calculations are independent of the baryon number generation history, because in our study $n_{\rm b}\equiv n^0_{\rm b} (a_0/a)^{3}$ is simply a proxy for $1/a^3$, not necessarily the actual baryon density. This will be justified so long as the baryon rest mass makes a negligible contribution to the overall mass-energy density. This is true for all of our calculations.

This choice of co-moving entropy normalization also allows us to make use of the {\it measured} entropy per baryon in photons. This quantity is measured independently at two different epochs: (1) Via the primordial deuterium abundance emerging from Big Bang Nucleosynthesis (BBN) at temperature $T \approx 0.1\,{\rm MeV}$ and gleaned from the isotope-shifted hydrogen absorption lines in damped Lyman-$\alpha$ systems along lines of sight to high redshift QSOs~\cite{Cooke2018,Mossa2020}; and (2) At $T\approx 0.2\,{\rm eV}$ via the ratio of the amplitudes of the acoustic peaks in the Cosmic Microwave Background (CMB) anisotropies~\cite{Planck2018}. Both methods yield an entropy per baryon in photons $s_0 \simeq 5.9\times10^{9}\,k_{\rm B}$.

The primordial deuterium abundance is a sensitive measure of $s_0$. The principal channel for assembly of deuterons ($D$) is through the competition of neutron ($n$) radiative capture on protons ($p$) and the reverse destruction reactions, summarized as $p+n \rightleftharpoons D+\gamma$. At high enough temperature, the forward and reverse rates of these reactions are large compared to the expansion rate and equal, i.e., in nuclear statistical equilibrium (NSE). These reactions stay in NSE until the temperature falls to about $80\,{\rm keV}$, when the neutron abundance crashes with a rather abrupt formation of alpha particles \cite{GrohsFuller2023}. The alpha formation epoch, in turn, depends on the entropy. The higher the entropy per baryon, the later the time and, hence, the lower the temperature at which $D$ is pulled out of NSE and, consequently, the higher its NSE abundance ($\propto\exp(BE/T)$ with $BE\approx 2.2$ MeV the $D$ binding energy). Subsequent $D$ destruction also depends on the entropy through the baryon density. In the end, the higher the entropy per baryon, i.e., the lower the baryon to photon ratio, the higher the deuterium abundance from BBN.

At the CMB epoch, $s_0$ determines the relative energy density of baryons to photons, $3 \rho_b / 4 \rho_\gamma \propto (s_0 T)^{-1}$, and hence the sound speed $c_s = [\,3\,(1 + 3 \rho_b / 4 \rho_\gamma \,)\,]^{-1/2}$, a key determinant of how gravitational potential wells and the acoustic peaks evolve with time. Additionally, a larger baryon abundance deepens the compression of odd-numbered acoustic peaks. In total, these effects ensure that the ratio of the amplitudes of the acoustic peaks is a sensitive measure of $s_0$.  

Our calculations provide evolutionary histories for $s$ in Eq.~(\ref{entropy}) in the presence of evaporating PBHs. These histories are constrained by requiring that $s = s_{\rm tot,0}$ at $T \sim 1$~MeV, where $s_{\rm tot,0}$ counts the total comoving radiation entropy per baryon prior to neutrino decoupling. At $T \sim 1$~MeV, the full radiation bath comprising photons ($g_\gamma = 2$), relativistic $e^\pm$ pairs ($g_e = 7/2$), and three active neutrino species ($g_\nu = 21/4$) has an effective $g_{\star s} = 2 + \frac{7}{2} + \frac{21}{4} = \frac{43}{4}$. Of this total statistical weight in relativistic particles, the photon-$e^\pm$ plasma accounts for $g_{\star s, \gamma e} = 2 + \frac{7}{2} = \frac{11}{2}$.  
The low-temperature photon entropy \lq\lq anchor\rq\rq\ measured by BBN and the CMB is related to $s_{\rm tot,0}$ by $s_0 = (g_{\star s, \gamma e}/g_{\star s}) \, s_{\rm tot,0} = (22/43) \, s_{\rm tot,0} \simeq 5.9 \times 10^9 \, k_{\rm B}$. Inverting this relation fixes our required target baseline at $T \sim 1$~MeV to $s_{\rm tot,0} = (43/22) \, s_0 \simeq 1.15 \times 10^{10} \, k_{\rm B}$.

Note that the neutrino contribution to $g_{\star s}$ and hence the ratio $s_0/s_{\rm tot,0}$ depends on the assumed neutrino chemical potentials. It might also depend on whether there are other relativistic particles that decouple roughly around the neutrino decoupling epoch. The entropy contained in the $e^\pm$-photon plasma will decrease slightly, by about $0.4\%$ in standard cosmology, as entropy flows from that component into the decoupling neutrinos \cite{Grohsetal2016}. That entropy transfer could be accentuated if there are additional BSM degrees of freedom that decouple at this time. In what follows we will assume that all neutrino chemical potentials are zero and that no such BSM particles are present.

The symmetry of homogeneity and isotropy on spacelike hypersurfaces $t={\rm constant}$ also suggests that matter and radiation comprise a perfect fluid with stress-energy tensor $T_{\rm perfect}^{\mu \nu} = P\,g^{\mu \nu} +\left( \rho + P \right) u^\mu u^\nu$, where $P$ is the pressure and $\rho$ is the mass-energy density. The four-velocity components $u^\mu$ in the FLRW co-moving coordinates are $u^0=1$ and all zero spacelike components, $u^i=0$. Strictly speaking, the homogeneity and isotropy symmetry of FLRW geometry admits an additional, dissipative term in the stress-energy tensor, $B^{\mu \nu}= - \zeta\,\left(3 {\dot{a}}/a \right)\,\left(g^{\mu \nu}+ u^\mu u^\nu \right)$~\cite{Weinberg:1971mx}. Here $\zeta$ is the coefficient of bulk viscosity. It will be small whenever the pressure is dominated by relativistic particles. The overall stress-energy tensor is then $T^{\mu \nu} = T^{\mu \nu}_{\rm perfect}+B^{\mu \nu}$.

The Einstein field equations in FLRW yield Eq.~(\ref{H}). A divergence free stress-energy tensor, ${T^{\mu \nu}}_{;\nu}=0$, ensures local energy and momentum conservation. In the limit where the pressure and mass-energy density are purely functions of temperature $T$, this condition implies that  $a^3\,\left(\rho+P \right)/T = a^3\,S$ is fixed. In the general case, where the proper entropy $S$ may not be a function of $T$ alone, and there are timelike heat flow sources, the time evolution of the entropy per baryon can be obtained by integrating over the time derivative of entropy per baryon ${\dot{s}} = ds/dt$, 
\begin{equation}
{\dot{s}} \geq \left(\dot{q}-\sum_i{\mu_i\, {\dot{Y}}_i}\right)/T\approx {\dot{q}}/T
\label{sdot}    
\end{equation}
where ${\dot{q}}$ is any timelike heat flow per baryon. This quantity is related to the heat flow per proper volume, ${\dot{Q}}$, through our normalization condition, ${\dot{q}}={\dot{Q}}/n_{\rm b}$ where, as above, $n_{\rm b}= n^0_{\rm b} (a_0/a)^{3}$, the proxy baryon density at scale factor $a$ where the heat flow occurs. In Eq.~(\ref{sdot}), $Y_i = n_i/n_{\rm b}$ is the abundance relative to baryons for particle or nuclear species $i$. Here $n_i$ and $\mu_i$ are the corresponding proper number density and chemical potential, respectively, for species $i$. For the relativistic particles that dominate the pressure in our calculations, the chemical potentials can be taken to be zero. Note that for species in thermal and chemical equilibrium $\sum_i{\mu_i \dot Y_i}=0$. For the baryonic component, nuclear statistical equilibrium will break down beginning at the $T \sim {\rm MeV}$ scale, the neutrino decoupling and BBN epoch. In broad brush, in BBN a quarter of the nucleons by mass are incorporated into alpha particles at $T\approx 80\,{\rm keV}$. The entropy per baryon contribution of this out of equilibrium process is $\int{ dt\,{\dot{s}}_{\rm BBN}} \approx \int{dt \left( -\sum_i{ \mu_i\, {\dot{Y}}_i} \right)/T } \sim 20\,k_{\rm B}$, which is negligible compared to $s_0$. We therefore employ only the last approximate relation in Eq.~(\ref{sdot}) in our calculations of PBH evaporation.


Entropy can be added by particle decay or by PBH evaporation, but these lead to different thermal histories. For a non-relativistic species of mass $m$ with a constant decay rate $\lambda_m$ and a fixed abundance relative to the thermal bath, the entropy production rate is $\dot{s} = \dot{q}/T \approx \lambda_m Y_m m / T$~\cite{Patwardhan2015,FKK}.
Because a PBH's mass-loss rate scales as $\dot{M} \propto -M^{-2}$, energy and entropy deposition are concentrated near the end of the PBH lifetime. Moreover, as the PBH shrinks, the disparity between the typical energy of the Hawking-emitted particles and the background plasma grows. 



This brings up another aspect of both particle decay-generated and PBH evaporation-generated entropy production. The standard model particles produced by these processes must scatter on the background particles in order to re-establish thermal equilibrium. That dissipative process generates entropy. This is why there is a \lq\lq $\ge$\rq\rq \ sign in Eq.~(\ref{sdot}).
 
We begin our calculation of PBH evaporation-driven entropy evolution at $T_i=100\,{\rm GeV}$, the EW scale. We end our calculations at $T_f=1\,{\rm MeV}$. For the PBH masses and initial densities we consider, we will have to start with already hefty entropy in order to have evaporation produce $s_{\rm tot,0}$ at $T_f$. The upshot is that, throughout the time frame of our calculations, the medium of the early universe will be a relativistic plasma with effectively zero chemical potential for all particles.

In that limit, the proper energy density and proper entropy density in this background bath of relativistic particles is, respectively,  
\begin{equation}
\rho_r=\frac{\pi^2}{30}g_\star(T) \, T^4,\qquad
S_r=\frac{2\pi^2}{45}g_{\star s}(T)\, T^3.
\label{rhor}
\end{equation}
with $g_{\star s}(T)=g_\star(T)$, the statistical weights in relativistic particles, taken from a tabulated Standard-Model thermal
history~\cite{SaikawaShirai2018,Husdal2016}. In principle, there could be a different value of this for the energy and entropy expressions, but with our assumption that all standard model particles are in thermal equilibrium, we can take them as equal.

Ignoring PBH rest-mass contributions to the energy density, and thereby assuring radiation-dominated conditions for the evolution of the universe up to age $t$, the total mass-energy inside the causal horizon $H^{-1}=2 t \approx \left( 90/8 \pi^3\right)^{1/2}\,g_\star^{-1/2} m_{\rm Pl}/T^2$ is
\begin{equation}
M_{\rm hor}\equiv \frac{4\pi}{3}\rho\,(2t)^{3}
\sim 10^5\,M_\odot\left(\frac{10.75}{g_\star}\right)^{1/2}
\left(\frac{\rm MeV}{T}\right)^2
\label{eq:Mhor}
\end{equation}
where $1\,{ M}_{\odot} \approx 2\times{10}^{33}\,{\rm g}\approx {10}^{60}\,{\rm MeV}$.
Table~\ref{tab:epochs} lists the temperature and the mass-energy inside the causal horizon at several key epochs.

\begin{table}[h!]
\centering
\begin{tabular}{cccc}
\toprule
Epoch & Temperature & $g_\star$ & Horizon Mass ($M_\odot$) \\
\midrule
EW Epoch & $\sim  100$ GeV & $\sim 100$ & $5 \times10^{-6}$  \\
QCD Epoch & $\sim  150$ MeV & $\sim 50$ & $1$ \\
$\nu$-decoupling, BBN & $10$ MeV--$10$ keV & $10.75$ & $10^3$--$10^9$ \\
CMB Decoupling & $0.2$ eV & \---- & $10^{16}$ \\
\bottomrule
\end{tabular}
\caption{Key epochs in the early universe with the corresponding temperature, relativistic particle statistical weight $g_\star$, and
total mass-energy inside the causal-horizon. Note that the CMB decoupling epoch is matter-dominated. 
}
\label{tab:epochs}
\end{table}

\section{Entropy Generation Calculations}
\label{sec:EGC}

Once formed, a PBH of mass $M$ radiates Hawking radiation \cite{Hawking1974,Hawking1975} and evaporates on a timescale $\tau\propto M^3$. Because evaporation returns the PBH's rest mass to the radiation bath, an abundant PBH population adds to the inventory of entropy per baryon. Thermal Hawking radiation is precisely the kind of timelike heat source discussed in Sec.~2.

PBHs lighter than $\sim5\times10^8\,$g evaporate completely before the beginning of the neutrino decoupling and BBN epoch at $T\sim1\,{\rm MeV}$. Consequently, it has been argued \cite{Carr2021,Auffinger2023} that these PBHs might leave no detectable signatures. 

If all PBHs have evaporated {\it well before} $T\approx 1\,{\rm MeV}$, then there would be a PBH mass window $5\times10^5$ --$5\times10^8\,$g that could be almost free of BBN and relic neutrino constraints. However, that does not mean that the time-temperature-scale factor evolution of the universe would be left unaltered by PBH evaporation, and there could conceivably be tell tale signatures in light element abundances, $N_{\rm eff}$, etc., as mentioned above.
 

Speculation on PBH constraints through entropy generation has a long history. Zel'dovich \& Starobinskii \cite{Zeldovich1976} required that the photon entropy released by evaporating PBHs not overproduce the observed entropy per baryon. The resulting constraint appears in the standard compilations of Carr, Gilbert \& Lidsey \cite{CarrGilbertLidsey1994} (their Fig.~1a) and Carr et al.~\cite{Carr2021} (their Fig.~1). The PBH mass range considered in that entropy constraint $\sim10^{5}$--$10^{9}\,$g, is the same as that considered here. 

We extend that treatment by numerically following the evolution of the coupled PBH--radiation background across the $5\times10^5$--$5\times10^8\,$g PBH mass window with the tabulated Standard-Model $g_\star(T)$. We can then recast the Ref.~\cite{Zeldovich1976} constraint through an assumed initial entropy per baryon fraction $\alpha$ and the initial PBH energy density fraction $\beta_{100}$ at $T=100\,{\rm GeV}$. We thereby expose a degeneracy between the pre-existing entropy generated by a presumed early inflation epoch and the PBH-generated entropy injection that the Ref.~\cite{Zeldovich1976} bound leaves implicit---and quantify the duration of the transient PBH-dominated era. 

PBHs form by the collapse of significant primordial overdensities. Early work \cite{Zeldovich1967,Hawking1971} showed that, during the radiation-dominated era, a region with density contrast $\delta\equiv\delta\rho/\rho\gtrsim0.1$--$0.3$ will evolve to form a gravitationally trapped surface. In many models the PBH mass is close to the horizon mass at formation \cite{CarrKuhnel2020}, and black holes born in a single epoch are well approximated by a monochromatic mass distribution \cite{CarrKuhnel2022}. This need not be the case. If the primordial fluctuations extend over a range of mass scales, the PBHs form over a prolonged period and the mass distribution is broad. One such scenario is collapse through cosmological vacuum phase-transition bubble collisions \cite{Crawford1982,Hawking1982,Kodama1982,Wasserman1986,FullerSchramm1992,Frieman1992,PatwardhanFuller2014}. This requires the bubble-nucleation rate per Hubble volume to be at least comparable to the expansion rate $H$. A significantly higher nucleation rate would mean that the entire causal horizon volume converts at once, leaving no time to form PBHs. A nucleation rate smaller than the expansion rate might mean few or no bubble wall collisions. We extend the analysis from a monochromatic PBH mass distribution to a lognormal mass function with the formalism of Ref.~\cite{Bellomo2018} in Appendix~\ref{app:poly}.

What might be the origin of the PBHs with the tiny masses that we consider? PBHs in our $5\times10^{5}$--$5\times10^{8}\,{\rm g}$ mass window correspond to the mass-energy inside the causal horizon at $T\sim 4\times10^{11}$--$1.4\times10^{13}\,{\rm GeV}$. 
Carr et al.~\cite{Carr2021} place the absolute floor of PBH mass near $1\,{\rm g}$ and regard our PBH mass window as allowed but essentially unconstrained. Hooper, Krnjaic and McDermott~\cite{HooperKrnjaicMcDermott2019} also suggest that such PBHs could form with masses near the horizon mass at the end of inflation, $M_{\rm hor}\sim 10^{4}\,{\rm g}$. Several mechanisms have been proposed that could produce PBHs in the mass range considered in this paper. These production mechanisms range from the preheating instability of the oscillating inflaton field~\cite{MartinPapanikolaouVennin2020}, the hybrid-inflation waterfall~\cite{GarciaBellidoLindeWands1996}, collapse during an inflaton-oscillation matter-dominated era~\cite{Harada2016}, first-order phase transitions at temperatures $T \sim 10^{12}$--$10^{13}\,{\rm GeV}$~\cite{LewickiToczekVaskonen2023,Gehrman2023}, and Q-ball or oscillon fragmentation~\cite{CotnerKusenkoTakhistov2018}. 

A Schwarzschild PBH has a temperature $T_{\rm H}=m_{\rm Pl}^2/(8\pi M)$, numerically $T_{\rm H}\simeq1.05\times10^7\,{\rm GeV}\,(10^6\,{\rm g}/M)$~\cite{Hawking1974,Hawking1975}. Two distinct degree-of-freedom
counts enter the problem and must not be conflated. The bath count $g_\star(T)$---the
species in thermal equilibrium in the radiation fluid at temperature $T$---fixes
$\rho_r$, the entropy density, and through them the expansion rate $H$ and the horizon
mass in Eq.~(\ref{eq:Mhor}). The emission count
$g_{\star,H}(T_{\rm H})$---the spin-weighted number of species light enough to be
radiated at the Hawking temperature $T_{\rm H}=m_{\rm Pl}^2/8\pi M$---instead fixes
the mass-loss rate and lifetime. These are given below. The two are evaluated typically at different
temperatures, because $T$ and $T_{\rm H}$ evolve independently in time. $g_\star(T(t))$
steps down as the radiation bath cools with the universal expansion, while
$g_{\star,H}(T_{\rm H}(t))$ would increase as the evaporating black hole shrinks and $T_{\rm H}$ climbs
past heavier particle mass thresholds. Over the $5\times10^5$--$5\times10^8\,$g PBH mass window, however,
$T_{\rm H}\sim10$--$10^4\,$TeV stays above every Standard-Model particle mass threshold for
essentially the whole PBH lifetime, so $g_{\star,H}\simeq108$ is constant to good approximation while $g_\star(T)$ still varies.

The PBH emits as a blackbody of temperature $T_{\rm H}$ from a horizon of area $A=4\pi r_s^2$, where the Schwarzschild radius is $r_s=2M/m_{\rm Pl}^2$. This means that the mass-loss rate scales as $\dot M\sim -g_{\star,H}\,A\,T_{\rm H}^4$. In turn, that implies that the PBH mass loss-rate is $\dot M\propto -g_{\star,H}\,m_{\rm Pl}^4/M^2$. The mass loss rate  falls as $M^{-2}$, but grows with the number of emitted particle species. With the greybody normalization of Page and the spin-weighted emission count $g_{\star,H}$ \cite{Hawking1975,Page1976,MacGibbon1991}, we have 
\begin{equation}
\dot M=-\frac{\mathcal{G}\,g_{\star,H}}{30720\pi}\frac{m_{\rm Pl}^4}{M^2}
\simeq -8.1\times10^{14}\,{\rm g\,s^{-1}}
\left(\frac{g_{\star,H}}{108}\right)\left(\frac{10^6\,{\rm g}}{M}\right)^2 ,
\label{eq:Mdot}
\end{equation}
with greybody factor $\mathcal{G}\simeq3.8$. Here $g_{\star,H}=\sum_i w_i\,g_{i,H}$ counts species with mass below $\sim T_{\rm H}$, with spin weights $g_{i,H}=\{1.82,1.0,0.41,0.05\}$ for, respectively, $s=\{0,\tfrac12,1,2\}$, and where the multiplicity $w_i=2s_i+1$ (massive) or $2$ (massless)~\cite{Page1976,MacGibbon1991}. As noted above, $g_{\star,H}\simeq108$ for the PBHs considered in this paper, assuming Standard-Model--only radiation products.

Eq.~\eqref{eq:Mdot} has the form $\dot M=-K/M^2$, with
$K=\mathcal{G}\,g_{\star,H}\,m_{\rm Pl}^4/30720\pi$, so
$d(M^3)/dt=3M^2\dot M=-3K$. This can be integrated to find the evaporating black hole mass as a function of time
\begin{equation}
M(t)=M_i\left(1-\frac{t}{\tau}\right)^{1/3},\qquad
\tau=\frac{M_i^3}{3K}
\simeq 4.1\times10^{-10}\,{\rm s}
\left(\frac{M_i}{10^6\,{\rm g}}\right)^3
\left(\frac{108}{\langle g_{\star,H}\rangle}\right),
\label{eq:tau}
\end{equation}
where $\langle g_{\star,H}\rangle$ is the lifetime-averaged value~\cite{HooperKrnjaic2021}, given by
$\langle g_{\star,H}\rangle^{-1}=(3/M_i^3)\int_0^{M_i}dM\,M^2/g_{\star,H}$. The
average here is over the black hole Hawking evaporation emission history, in close analogy with the
quark-gluon jet treatment of MacGibbon~\cite{MacGibbon1991}. For the Standard
Model ($\langle g_{\star,H}\rangle\simeq108$),
$\tau\simeq 5\times10^{-11},\,5\times10^{-5},\,5\times10^{-2}\,$s for
$M_i=5\times10^5,5\times10^7,5\times10^8\,$g, respectively. 

The $M^3$ scaling of $\tau$ is what enables the heavier black holes in this mass window to contribute an increasing share of the overall mass-energy relative to the share provided by the background standard model radiation. The upper end of this PBH mass range, $M_i=5\times10^8\,$g, is where evaporation reheats the bath only to $T_{\rm RH}\simeq 5\,$MeV. (We describe below our adopted prescription for calculating $T_{\rm RH}$.) This temperature may be less susceptible to neutrino decoupling and BBN constraint~\cite{HooperKrnjaic2021}. For PBH masses above this range, neutrino decoupling and BBN constraints~\cite{Carr2021,Auffinger2023} are likely.

The Friedmann equation, Eq.~(\ref{H}), including just radiation and PBH mass, can be expressed as
\begin{equation}
H^2=\frac{8\pi}{3}\frac{\rho_r+\rho_{\rm PBH}}{m_{\rm Pl}^2}.
\label{eq:friedmann}
\end{equation}
The radiation bath carries the proper energy and entropy densities given in Eq.~$\left(\ref{rhor}\right)$. 
As discussed above, we take $g_\star(T)$ from the tabulated Standard-Model thermal history~\cite{SaikawaShirai2018,Husdal2016}. 

A monochromatic PBH population has a single mass $M(t)$ with time dependence taken
from Eq.~\eqref{eq:tau}. The number density of PBHs will redshift as pressure-less matter,
$\dot n_{\rm PBH}+3H n_{\rm PBH}=0$, yielding \ $n_{\rm PBH}\propto a^{-3}$, with
$\rho_{\rm PBH}=n_{\rm PBH}M$. The energy injected into radiation per unit physical
volume is the product of the PBH evaporation mass-loss rate and the proper number density,
${\dot{Q}}\equiv -n_{\rm PBH}\dot M=\rho_{\rm PBH}K/M^3$. Using energy conservation,
$\dot\rho_{\rm tot}+3H(\rho_{\rm tot}+p_r)=0$ with $p_r=\rho_r/3$, and the evolution equations are
\begin{equation}
\dot\rho_{\rm PBH}+3H\rho_{\rm PBH}=-{\dot{Q}},\qquad
\dot\rho_r+4H\rho_r=+{\dot{Q}}.
\label{eq:continuity}
\end{equation}
We integrate these equations and, simultaneously, use Eq.~(\ref{sdot}) to track the entropy addition from PBH evaporation 
\begin{equation}
\dot s=\frac{\dot{Q}}{n_b\,T},\qquad
s_f=s_i+\int_{t_i}^{t_f}\!dt\,\frac{\dot{Q}}{n_b\,T},
\label{eq:entropy}
\end{equation}
where $n_b\propto a^{-3}$ is the baryon-density proxy of Sec.~2 and the $1/T$ weighting
of the integrand means a fixed amount of injected energy makes more entropy when
deposited later and cooler. Longer lived (i.e., heavier) PBHs inject entropy more efficiently
than light ones. Matching the final value $s_f$ to the observed anchor of
$s_{\rm tot, 0}$ turns this growth into a bound on the initial PBH abundance. 

We parameterize the initial inventory of entropy per baryon $s_i$ through the parameter
\begin{equation}
\alpha\equiv\frac{s_i}{s_{\rm tot, 0}},\qquad 0<\alpha\le1,
\label{eq:fdef}
\end{equation}
the ratio of $s_i$ to the final, target value $s_{\rm tot, 0}$.

Both the Hawking temperature $T_{\rm H} \propto 1/M$ and the black hole evaporation heating rate ${\dot{Q}} \propto {\dot{M}} \propto 1/M^2$ will be singular as the evaporating PBHs approach zero mass. This presents an apparent numerical problem in calculating the radiation temperature evolution of the universe, which 
seems especially acute when the universe is PBH mass-dominated (i.e., matter-dominated). However, there is no real issue here because $\dot Q dt=-n_{\rm PBH}\dot M dt=-n_{\rm PBH}dM$ is always well behaved. In practice, we evaluate the PBH mass analytically, $M(t)=M_i(1-t/\tau)^{1/3}$, and set $\dot Q=0$ for $t\geq\tau$. Although $\dot Q$ itself grows as $(\tau-t)^{-2/3}$ near $t=\tau$, the injected energy remains finite, and an adaptive stiff (BDF) integrator resolves this behavior without regularization; the total energy injected into the radiation bath reproduces the initial PBH mass-energy to better than $0.01\%$.


For comparison with an analytic prescription, we contrast the reheating temperature obtained from our numerical solution with the analytic sudden-decay estimate of Ref.~\cite{HooperKrnjaic2021}. The estimate assumes that PBHs dominated the energy density at evaporation and estimates the radiation temperature just after complete evaporation by matching $\rho_{\rm PBH}(t)$ to the radiation energy density using a sudden decay, that is $\rho_{\rm PBH}(\tau)=m_{\rm Pl}^2/6\pi\tau^2=(\pi^2/30)g_\star T_{\rm RH}^4$, where $\tau$ is the lifetime of the PBHs. In matter domination $H(t)=2/(3\,t)$, so $\rho_{\rm PBH}(t)=3m_{\rm Pl}^2H^2/8\pi=m_{\rm Pl}^2/(6\pi t^2)$, and equating to $(\pi^2/30)g_\star T_{\rm RH}^4$ gives 
\begin{equation}
T_{\rm RH}\simeq 30\,{\rm GeV}
\left(\frac{g_{\star,H}}{108}\right)^{1/2}
\left(\frac{10^6\,{\rm g}}{M_i}\right)^{3/2}
\left(\frac{90}{g_\star(T_{\rm RH})}\right)^{1/4}.
\label{eq:TRH}
\end{equation}
The normalization $g_\star(T_{\rm RH})=90$ corresponds to the Standard Model relativistic particle count at reheating temperature $T_{\rm RH}\sim30\,$GeV, where the top quark, Higgs, and EW gauge bosons are partially Boltzmann-suppressed and the effective $g_\star$ lies between $86.25$ and $106.75$. Numerically, we identify $T_{\rm RH}$ with the maximum of the bath temperature $T(t)$ near $t=\tau$, taken from the same integration of Eqs.~\eqref{eq:friedmann}--\eqref{eq:entropy} used throughout this work; when the PBHs dominate, this maximum occurs at $t=\tau$, i.e., at complete evaporation. For given $M_i$ and the initial PBH abundance parameter $\beta_{100}$ (see below), this integration fixes both $T_{\rm RH}$ and the factor by which the entropy per baryon grows, and hence the initial entropy fraction $\alpha$ for which the final entropy per baryon equals $s_{\rm tot,0}$. Comparing the numerical $T_{\rm RH}$ along the contours $\alpha=10^{-1}$, $10^{-2}$, and $10^{-4}$ with Eq.~\eqref{eq:TRH}, evaluated with $\tau$ from Eq.~\eqref{eq:tau} and $g_\star(T_{\rm RH})$ solved self-consistently, we find agreement to about ten percent at the low-mass end of the window and about three percent at the high-mass end.
 
In our calculations, we impose the initial conditions at $T_i=100\,$GeV, just below the EW transition, with $g_{\star,i}=106.75$. The PBH abundance at this epoch is parameterized by
\begin{equation}
\beta_{100}\equiv\frac{\rho_{{\rm PBH},i}}{\rho_{{\rm tot},i}}\bigg|_{T_i=100\,{\rm GeV}},
\label{eq:beta100}
\end{equation}
while the entropy inventory is parameterized by $\alpha$ of Eq.~\eqref{eq:fdef}. We reserve the parameter $\beta$ for its standard meaning in the PBH literature: the energy density fraction at the PBH {\it formation} epoch. For black holes formed at horizon crossing, formation occurs at $T_{\rm form}(M)\simeq9.7\times10^{12}\,{\rm GeV}\left(10^{6}\,{\rm g}/M\right)^{1/2}$. Since $\rho_{\rm PBH}/\rho_r$ grows in proportion to the scale factor between the PBH formation epoch and $T_i$, the two variables are related by
\begin{equation}
\frac{\beta_{100}}{1-\beta_{100}}=\frac{\beta}{1-\beta}\;\frac{T_{\rm form}(M_i)}{T_i}.
\label{eq:beta100rel}
\end{equation}
The growth factor is $T_{\rm form}/T_i\sim10^{9}$--$10^{11}$ across our considered PBH mass range. So, for example, a formation fraction as small as $\beta\sim10^{-12}$ gives $\beta_{100}\sim0.1$. Our integration never references the formation epoch, only the epoch where the radiation temperature is $T_i$. Consequently, $\beta_{100}$ is a formation-agnostic variable, while Eq.~\eqref{eq:beta100rel} gives the relation between the formation epoch $\beta$ at temperature $T_{\rm form}$ and $\beta_{100}$ at $T_i$.

Before significant evaporation $M\simeq M_i$ and ${\dot{Q}}\simeq0$, and consequently
$\rho_{\rm PBH}\propto a^{-3}$ falls more slowly than $\rho_r\propto a^{-4}$. The
ratio $\rho_{\rm PBH}/\rho_r$ grows roughly in proportion to $a\propto t^{1/2}$. Starting
from $\beta_{100}/(1-\beta_{100})$ at $t_i$, this ratio reaches unity at
$t_{\rm eq}\simeq t_i\left[(1-\beta_{100})/\beta_{100}\right]^{2}$. A PBH-dominated 
era develops only if $t_{\rm eq}\lesssim\tau$, which leads to the condition
\cite{HooperKrnjaic2021},
\begin{equation}
\frac{\rho_{{\rm PBH},i}}{\rho_{r,i}}\gtrsim
(8\times{10^{-5}})\left(\frac{100\,{\rm GeV}}{T_i}\right)
\left(\frac{3\times{10^8}\,{\rm g}}{M_i}\right)^{3/2}.
\label{eq:domcond}
\end{equation}
We track the duration in e-folds,
$\Delta N_{\rm MD}=\ln(a_{\rm end}/a_{\rm onset})$, between the first and last crossings of
$\rho_{\rm PBH}=\rho_r$. At fixed $M_i$ the entropy growth $s_f/s_i=1/\alpha$ is monotonic in
$\beta_{100}$, and for each value of $\alpha$ there is a unique $\beta_{100}(M_i;\alpha)$ that reproduces
the measured final entropy per baryon $s_0$. The limit $\alpha\to1$ permits
almost no injection, with the percent-level measurement of the baryon-to-photon ratio $\eta_b$ setting the practical
sensitivity floor. The opposite limit is fixed by the requirement that the pre-PBH radiation bath carry
at least one unit of $k_{\rm B}$ in the entropy per baryon. Since
$s_{\rm tot, 0}=(43/22) \, [2\pi^4/45\zeta(3)]\,\eta_b^{-1}\simeq7.04\,\eta_b^{-1}$, an initial entropy per baryon
$s_i\simeq1$---equivalently a pre-PBH baryon-to-entropy ratio of order unity, the largest
physical asymmetry---corresponds to
$\alpha\to\alpha_{\min}=1/s_{\rm tot, 0}\simeq8.7\times10^{-11}$ and to the maximum entropy growth
$s_f/s_i\simeq s_{\rm tot, 0}\simeq1.15\times10^{10}$. This is the Zel'dovich--Starobinskii  exclusion limit
\cite{Zeldovich1976,CarrGilbertLidsey1994}.

Contours of constant $\alpha$ admit a simple analytic description. Radiation of energy density $\rho_r$ at temperature $T$ carries entropy density $4\rho_r/3T$, so an instantaneous conversion of the PBH mass into radiation at $T_{\rm RH}$ raises the entropy by $[\beta_{100}/(1-\beta_{100})]\,T_i/T_{\rm RH}$ in units of $s_i$. During PBH domination ($a\propto t^{2/3}$), however, the mass fraction $-dM/M_i=\frac{1}{3}(1-x)^{-2/3}dx$ released at $x\equiv t/\tau$ (Eq.~\eqref{eq:tau}) redshifts as radiation by an additional factor $a(t)/a(\tau)=x^{2/3}$ before evaporation ends. This reduces the injected energy by $\frac{1}{3}\int_0^1 x^{2/3}(1-x)^{-2/3}dx=4\pi/(9\sqrt{3})$, and the entropy by its $3/4$ power, giving
\begin{equation}
\frac{1}{\alpha}-1\simeq\left(\frac{4\pi}{9\sqrt{3}}\right)^{3/4}\frac{\beta_{100}}{1-\beta_{100}}\,\frac{T_i}{T_{\rm RH}}
\approx0.85\,\frac{\beta_{100}}{1-\beta_{100}}\,\frac{T_i}{T_{\rm RH}}.
\label{eq:alphaanalytic}
\end{equation}
Eq.~\eqref{eq:alphaanalytic} agrees with our numerical solutions to within $8\%$ for all $\alpha$, and to within $3\%$ for $1/\alpha\gg1$. With $T_{\rm RH}(M_i)$ from Eq.~\eqref{eq:TRH}, it gives the contours
\begin{equation}
\beta_{100}\simeq\left[1+0.85\,\frac{\alpha}{1-\alpha}\,\frac{T_i}{T_{\rm RH}(M_i)}\right]^{-1}
\propto\left(\frac{1}{\alpha}-1\right)M_i^{-3/2}\quad(\beta_{100}\ll1),
\label{eq:beta100analytic}
\end{equation}
and, through Eq.~\eqref{eq:beta100rel}, the formation-epoch fraction
\begin{equation}
\beta\simeq\frac{(1/\alpha-1)\,T_{\rm RH}(M_i)}{0.85\,T_{\rm form}(M_i)}\propto\left(\frac{1}{\alpha}-1\right)M_i^{-1},
\label{eq:betaanalytic}
\end{equation}
independent of the initial temperature $T_i$.

What about the entropy associated with the internal degrees of freedom of the PBHs? A black hole has a Hawking-Bekenstein entropy proportional to its surface area. For a Schwarzschild black hole of mass $M_{\rm BH}$ that is  $S_{\rm BH} = 4 \pi M_{\rm BH}^2/m_{\rm Pl}^2$. For PBHs with number density $n_{\rm PBH}$, all possessing mass $M_{\rm PBH}$, the Hawking-Bekenstein entropy per proper spacelike volume is $S_{int} = n_{\rm PBH}\cdot S_{\rm PBH} $. The ratio of this entropy to the radiation entropy density at temperature $T$ is 
\begin{equation}
\gamma \equiv {{S_{\rm int} }\over{S_r }} = {{{90 }\over{\pi }}}{\left({{M_{\rm PBH}^2 }\over{m_{\rm Pl}^2 }}\right)}{{\left({{n_{\rm PBH} }\over{ g_\star T^3}}\right)}}\ \Rightarrow\ \gamma_i = 3 \pi  {\left({{M^i_{\rm PBH} }\over{m_{\rm Pl}^2 }}\right)}{\left({{\beta_{i} }\over{1-\beta_{i} }}\right)}\,T_i,
\label{eq:HBgamma}    
\end{equation}
where the expression on the right is the value of $\gamma$ for an initial temperature $T_i$, energy fraction $\beta_i$ and PBH mass $M^i_{\rm PBH}$. 

Over the parameter ranges of our calculations, $\gamma$ is small. For example, for initial PBH mass $M_{\rm PBH}^i=3\times{10}^8\,{\rm g}$, $\alpha = {10}^{-2}$ and $\beta_{100} = {10}^{-2}$, the initial entropy ratio is $\gamma_i\approx {10}^{-5}$. For the same PBH mass but $\alpha = {10}^{-4}$ and $\beta_{100} = 0.5$, rather extreme initial conditions, $\gamma_i\sim {10}^{-3}$. Note that since $n_{\rm PBH} \propto 1/a^{3}$ and $T \propto 1/a$ for constant $g_\star$, and assuming negligible translational entropy from the PBHs, we expect $\gamma$ to be roughly a co-moving invariant. Indeed, in adiabatic expansion both $S_{\rm int}$ and $S_r$ scale as $a^{-3}$, so $\gamma$ is constant until PBH evaporation, which only decreases it.

It is interesting to note that the PBH number densities in the above examples are large.  For a given energy fraction $\beta_{100}$, the PBH number density is roughly
\begin{equation}
n_{\rm PBH} \approx {\left({{ \beta_{100}}\over{1-\beta_{100} }}\right)}{\left({{g_\star \pi^2 T^4 }\over{30 }}\right)}{{1 }\over{M_{\rm PBH} }}\ \Rightarrow\ 2\times{10}^{16}\,{\rm cm}^{-3},    
\label{eq:n_pbh}
\end{equation}
where the numerical value on the right is for $T = 100\,{\rm GeV}$, $M_{\rm PBH} = 3\times{10}^8\,{\rm g}$, $\alpha = {10}^{-2}$, and $\beta_{100} = {10}^{-2}$. Using Eq.~\eqref{eq:Mhor} for $T=100\,{\rm GeV}$ gives a causal horizon volume  $\approx 12\,{\rm cm}^3$. The Schwarzschild radius for PBHs is $r_s = 2 M_{\rm PBH}/m^2_{\rm Pl} \approx (4.5\times{10}^{-7}\,{\rm f})(M_{\rm PBH}/3\times{10}^8\,{\rm g} )$. This is truly microscopic, with the typical distance between PBHs some 14 orders of magnitude larger than the typical Schwarzschild radius for $T=100\,{\rm GeV}$, $M_{\rm PBH} = 3\times{10}^8\,{\rm g}$ and $n_{\rm PBH}=2\times{10}^{16}\,{\rm cm}^{-3}$. Nevertheless, the parameters we consider in our calculations have prodigious PBH densities. This has important implications for potential gravitational wave constraints.
The tiny Schwarzschild radii, and correspondingly tiny surface areas of the PBHs considered here also justify our neglect of PBH accretion in our expression for ${\dot{M}}$ in Eq.~\eqref{eq:Mdot}. 

It is important to note that our calculations rely on two assumptions. First, we assume a constant emission coefficient $\mathcal{G}\,g_{\star,H}$ in Eqs.~\eqref{eq:Mdot}--\eqref{eq:tau}. This is justified because $T_{\rm H}$ stays above the Standard Model particle mass spectrum threshold whenever PBH Hawking evaporation is a significant timelike heat flux. 
Second, we take the Hawking radiation to thermalize {\it instantaneously}. Since the dissipative re-equilibration of the emitted particles with the background plasma can only add entropy, our calculations provide a lower limit to injected entropy. In that sense, the parameter limits found here are conservative. 

To summarize our calculations: We integrate the coupled system, Eqs.~\eqref{eq:friedmann}--\eqref{eq:entropy}, from
$T_i=100\,$GeV over the window $5\times10^5\le M_i/{\rm g}\le5\times10^8$ solving for
$\ln T,\ \ln\rho_{\rm PBH},\ \ln a,\ \mathrm{and}\ s$. The measure for the relativistic degrees of freedom for the radiation bath,
$g_\star(T)$, is taken from the tabulated Standard-Model equation of
state~\cite{SaikawaShirai2018,Husdal2016} and interpolated along $T(t)$. The relativistic degrees of freedom for the PBH Hawking radiation is held constant inside the evaporation coefficient
$K=\mathcal{G}g_{\star,H}m_{\rm Pl}^4/30720\pi$ (numerically
$K \approx (9.5\times{10^{85}}\,{\rm MeV}^4) \left(g_{\star,H}/108 \right) \left(\mathcal{G}/3.8 \right) \simeq8.2\times10^{26}\,{\rm g^3\,s^{-1}}$). The heat source term is the Hawking luminosity of the PBHs,
$\dot Q=n_{\rm PBH}K/M^2$, with $M(t)$ from Eq.~\eqref{eq:tau}. The integration
stops at $T=1\,$MeV. The matter domination duration, $\Delta N_{\rm MD}=\ln(a_{\rm end}/a_{\rm onset})$, is read off
between the first and last crossings of $\rho_{\rm PBH}=\rho_r$.

\begin{figure}[!htb]
\centering
\includegraphics[width=0.95\textwidth,keepaspectratio]{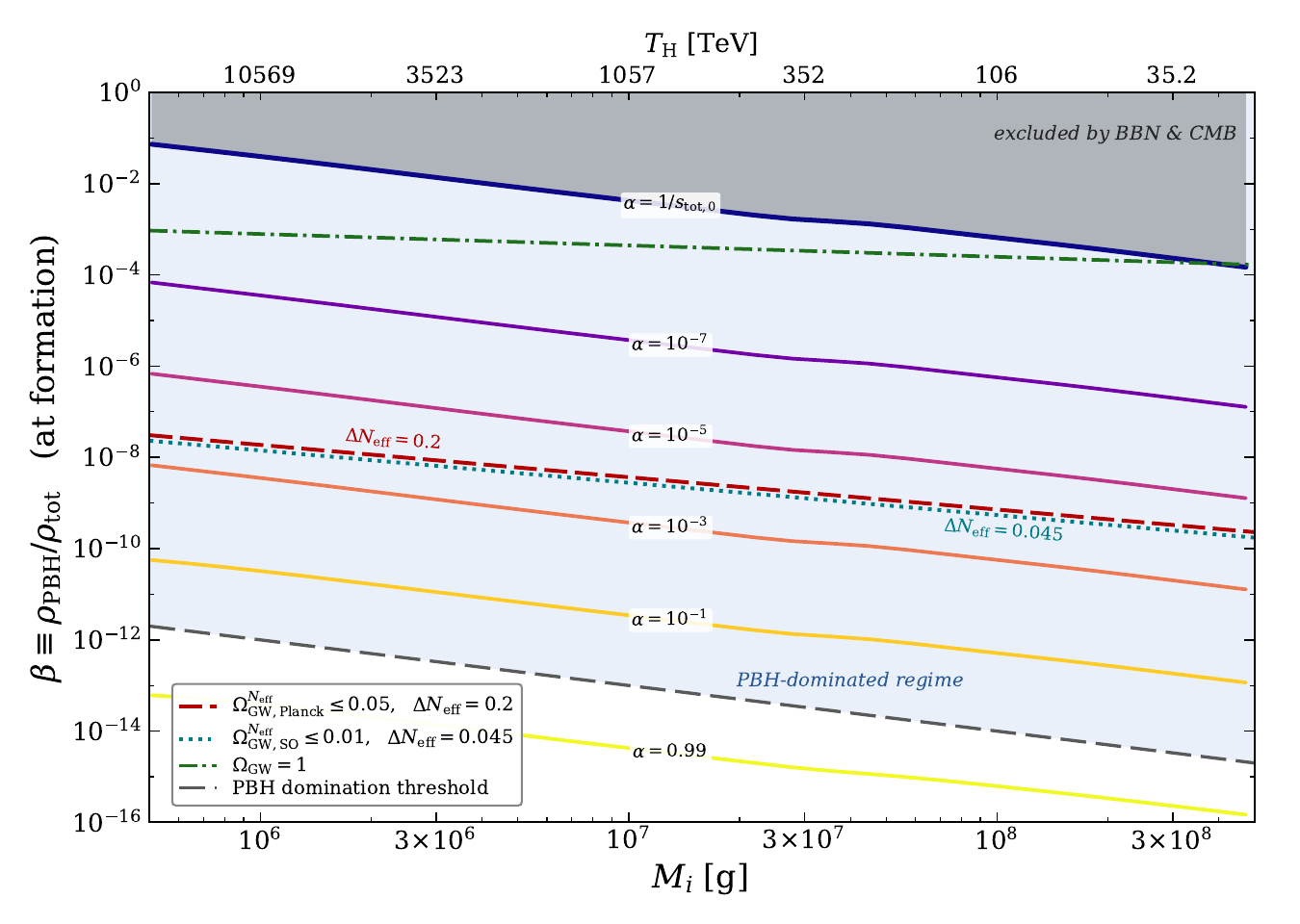}
\caption{Contours of PBH evaporation-induced entropy injection  as functions of the formation-epoch PBH fraction of total mass-energy $\beta$ (related to $\beta_{100}$ through Eq.~\eqref{eq:beta100rel}) and initial PBH mass  $M_i$. Solid colored curves: contours of constant $\alpha =s_i/s_{\rm tot, 0}$ (this work), labeled inline. The $\alpha=1/s_{\rm tot, 0}$ contour is the classical Zel'dovich--Starobinskii entropy exclusion~\cite{Zeldovich1976,CarrGilbertLidsey1994}, and the dark shaded region above it is excluded by the observed entropy per baryon $s_0$. Dashed red and dotted teal: the
induced gravitational wave bound of Dom\`enech et al.~\cite{DomenechLinSasaki2021},
Eq.~\eqref{eq:betaGW}, for a gravitational wave energy density
$\Omega_{\rm GW}^{N_{\rm eff}}\le(7/8)(4/11)^{4/3}\,\Delta N_{\rm eff}$, evaluated with the
Planck limit $\Delta N_{\rm eff}=0.2$~\cite{Planck2018}
($\Omega_{\rm GW,Planck}^{N_{\rm eff}}$) and with the forecast Simons Observatory (SO) sensitivity $\Delta N_{\rm eff}=0.045$~\cite{SOELAT2025}
($\Omega_{\rm GW,SO}^{N_{\rm eff}}$), respectively. Dash-dotted green: the gravitational wave back reaction consistency condition of Papanikolaou et al.~\cite{Papanikolaou2021}. Long-dashed gray: the PBH domination threshold; the light shaded region above it passes through a transient matter-dominated phase.}
\label{fig:formation}
\end{figure}

\section{Overview of Results}
\label{sec:OR}

There are a number of immediate takeaways from our calculations. First, positing a population of PBHs at some initial temperature can significantly alter the thermal history of the early universe. This remains the case even when we demand production of the observed entropy per baryon by the time low temperatures are reached, and even when we impose other constraints as we will discuss below. Second, the timelike heat flow and consequent entropy generation from evaporating PBHs are nonlinear in PBH mass. Higher mass PBHs deposit heat at later times. This is because most of their heat production is near the end of their lifetime, $\tau$, which scales as the cube of the PBH mass. The longer $\tau$, the lower will be the temperature of complete PBH evaporation and, hence, the higher will be the entropy injected for a given heat flow. The very sudden addition of entropy near complete PBH evaporation is a key feature of many of our calculated thermal histories. Finally, all of our calculated entropy histories show a degeneracy between an assumed initial PBH mass-energy density fraction and an assumed initial post-inflation entropy. Following the evolution of the parameter $\alpha=s_i/s_{\rm tot, 0}$ separates the pre-existing entropy per baryon from the PBH evaporation-driven entropy injection. 

\begin{figure}[!htb]
\centering
\includegraphics[width=0.95\textwidth,keepaspectratio]{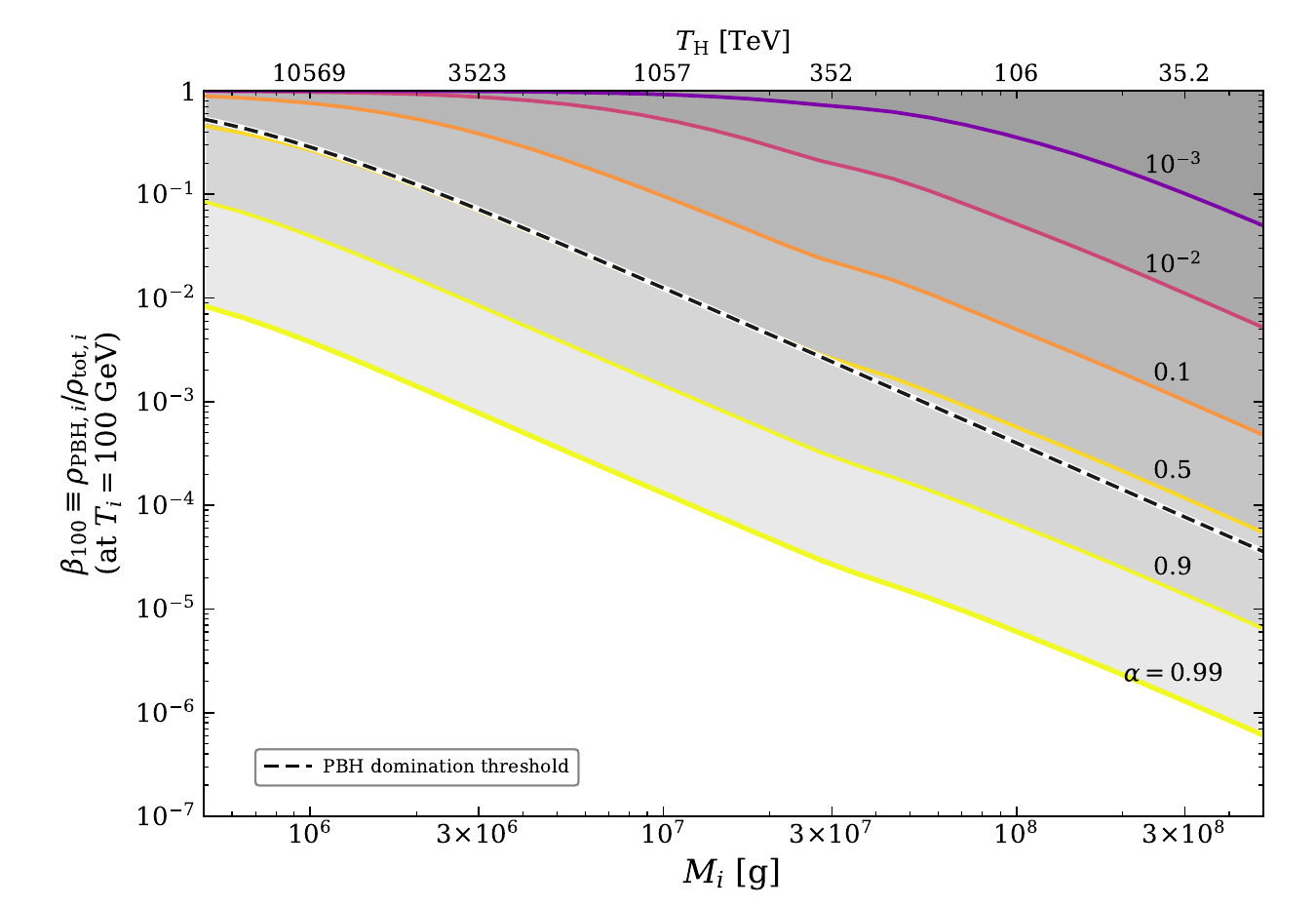}
\caption{Contours of entropy injection ($\alpha=s_i/s_{\rm tot, 0}$) in the $\beta_{100}$ versus $M_i$ plane. This is the same as Fig.~\ref{fig:formation},
but now using $\beta_{100}$, the energy fraction at $T_i = 100\, {\rm GeV}$.
Note that there is one colored curve per fixed
$\alpha$. Curves nearer $\alpha=1$ permit less entropy injection. The
$\alpha=0.99$ curve corresponds to the $1\sigma$ precision of the BBN determination
of $\eta_b$. The dashed black curve is the PBH domination threshold of
Eq.~\eqref{eq:domcond}. Above it, the PBH mass dominates the total mass-energy density before
PBH evaporation. The top axis gives the Hawking temperature of the corresponding mass on the lower horizontal axis.}
\label{fig:dilution}
\end{figure}

The lower edge of our selected PBH mass range is set by demanding that evaporation terminates just below the electroweak scale, $T_{\rm RH}\simeq80\,$GeV at $M_i=5\times10^5\,$g. The lifetime of a PBH of this mass is $\tau\simeq5\times10^{-11}\,$s, 
comparable to the age of the universe at the initial epoch,
$t_i=m_{\rm 
Pl}/(3.32\sqrt{g_\star}\,T_i^{2})\simeq2.3\times10^{-11}\,$s.  At the upper edge of our considered PBH mass range, $M_i=5\times10^{8}\,$g, the lifetime is
$\tau\simeq5\times10^{-2}\,$s and $T_{\rm RH}\simeq 5\,$MeV, according to the prescription summarized by 
Eq.~\eqref{eq:TRH}. If entropy is added at temperatures below $T\sim 5\,{\rm MeV}$, it cannot be guaranteed that the neutrino sector can re-thermalize and weak interactions re-establish chemical equilibrium in a manner that would give standard model BBN light element abundance yields~\cite{HooperKrnjaic2021,Hannestad2004,deSalas2015}. We discuss this issue below.

\begin{figure}
\centering
\includegraphics[width=0.95\textwidth,keepaspectratio]{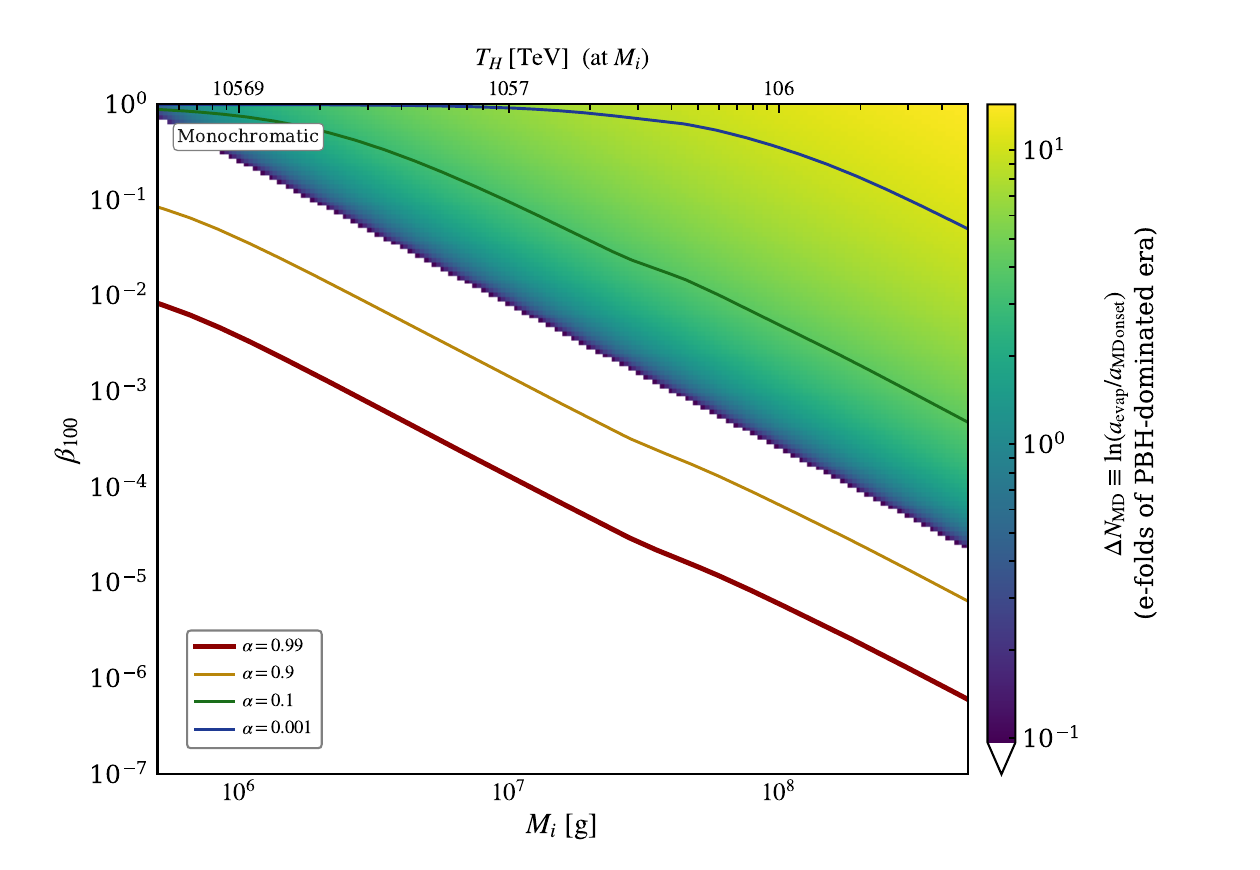}
\caption{Contours in the $(M_i,\beta_{100})$ plane of duration of the PBH-dominated phase, $\Delta N_{\rm MD}=\ln(a_{\rm end}/a_{\rm onset})$. Here white cells denote parameter values with no resolvable matter-dominated era. The $\alpha$ contours of Fig.~\ref{fig:dilution} are overlaid.}
\label{fig:nmd}
\end{figure}

Integrating the coupled PBH and radiation equations from $T_i=100\,$GeV for an initial PBH mass $M_i$, an initial entropy per baryon fraction  $\alpha=s_i/s_{\rm tot, 0}$, and an initial PBH energy fraction $\beta_{100}$ at $100\,$GeV, and requiring the final entropy per baryon to equal the measured $s_0$, yields a family of contours in $(M_i,\beta_{100})$. These contours delimit possible thermal and entropy histories of the early universe.

Fig.~\ref{fig:formation} presents our results in terms of the quantity typically used in the PBH literature: The 
formation-epoch energy fraction $\beta$, which is related to $\beta_{100}$, the energy fraction at $T_i = 100\, {\rm GeV}$, 
via Eq.~\eqref{eq:beta100rel}. The solid colored curves are contours of 
constant $\alpha$. The 
$\alpha=1/s_{\rm tot, 0}$ contour is the Zel'dovich--Starobinskii entropy  limit 
\cite{Zeldovich1976,CarrGilbertLidsey1994}, above which reproducing the observed $s_0$ would require an 
initial entropy per baryon ratio exceeding unity (dark shading). For comparison, we overlay the induced 
gravitational wave-BBN bound of Dom\`enech et al.~\cite{DomenechLinSasaki2021}, the 
gravitational wave back reaction consistency condition of Papanikolaou et al.~\cite{Papanikolaou2021}, 
and the PBH domination threshold (light shading above it).  Both gravitational wave bounds have their origin in 
Poisson fluctuations during the PBH domination epochs. These fluctuations source a stochastic gravitational wave 
background, mostly generated during the sudden return to radiation domination. Because gravitational 
waves redshift as radiation, the background adds to the relativistic energy density. This is the origin of the
Ref.~\cite{DomenechLinSasaki2021} bound, essentially arising from a BBN limit on extra relativistic energy density. Ref.~\cite{Papanikolaou2021} imposes only the weaker consistency requirement 
that the induced gravitational radiation not contribute significantly to the background energy density. This is why the two curves lie 
several orders of magnitude apart. The $\alpha=0.99$ contour indicates where the PBH entropy 
generation is consistent with the current uncertainties in the BBN-inferred value of $s_0$. 

Fig.~\ref{fig:dilution} shows the same contours as in Fig.~\ref{fig:formation}, but in terms of $\beta_{100}$, the PBH energy fraction at $T_i =100\,{\rm GeV}$.
\begin{figure}
\centering
\includegraphics[width=0.95\textwidth,keepaspectratio]{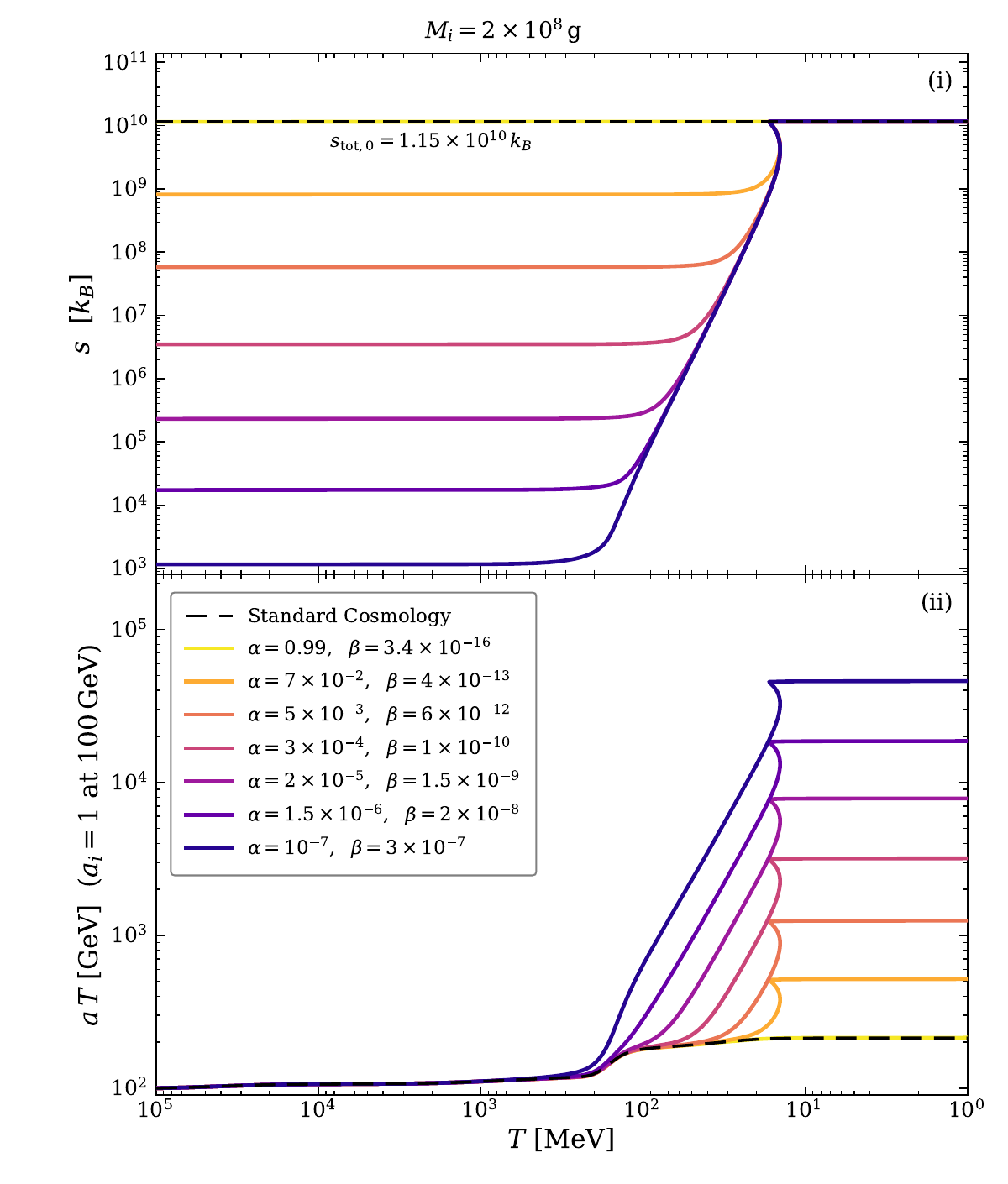}
\caption{Entropy, $s$, (upper panel (i)) and the scale factor\--temperature product, $a T$, (lower panel (ii)) evolution with temperature $T$ for an assumed initial PBH mass $M_i=2\times10^{8}$g. Both panels share the temperature axis. The
color coding for evolutionary tracks with various initial $\alpha=s_i/s_{\rm tot,0}$ and formation-epoch fraction $\beta$ values are shown in the inset legend in the lower panel (ii). Both panels share this color coding. The product of scale factor and temperature $aT$ is normalized to $a_i=1$ at $100\,{\rm GeV}$ for all seven
histories. The curves for $aT$ are indistinguishable while the expansion is adiabatic,
drifting upward as $g_{\star s}(T)$ falls through the successive Standard-Model
thresholds. They start to separate when significant PBH evaporation occurs. The injected entropy permanently
offsets each history from the standard-cosmology curve (dashed line, lower panel).
}
\label{fig:evol2e8}
\end{figure}

Fig.~\ref{fig:nmd} shows the duration of the PBH rest mass-induced matter-domination phase, $\Delta N_{\rm MD}$, over the
$(M_i,\beta_{100})$ parameter space, with the $\alpha$ contours overlaid as in the other figures. At the high-mass end of the window, transient PBH mass domination lasts about one e-fold for $\alpha=0.5$, growing to about 4 and 10 e-folds along the $\alpha=0.1$ and $\alpha=10^{-3}$ contours, respectively, while remaining compatible with the observed entropy per baryon.

Fig.~\ref{fig:evol2e8} illustrates the entropy evolution of the universe for an assumed  monochromatic PBH mass distribution with initial PBH mass 
$M_i=2\times10^{8}\,$g for various initial values of the entropy per baryon $s_i$. In panel (i), 
each curve starts on $s=\alpha\,s_{\rm tot, 0}$ as the initial entropy state, then evolves with heat 
injected by PBH Hawking radiation, and reaches $s_{\rm tot, 0}$ near $T\sim20\,$MeV. The initial fraction $\beta(M_i;\alpha)$ shown in the 
legend is chosen to ensure this closure. Panel (ii) shows the same evolution scenarios but for the product of scale factor and temperature, $a T$. 
This product would be fixed in an adiabatically expanding universe with a fixed $g_{\star s}$. Its slow rise between the EW ($T \sim 100\,{\rm GeV}$) and QCD ($T \approx 150\,{\rm MeV}$) scales merely reflects $a T\propto g_{\star s}^{-1/3}$ as the bath cools and the relativistic degrees of freedom decrease accordingly, reflecting the successive Standard Model particle  mass thresholds. The sharp change near the end of each curve is the reheating arising from the Hawking radiation of the evaporating PBHs at the end of their lifetime. This reheating is fairly abrupt in time. Rapid heat injection can lead to the \lq\lq back bending\rq\rq\ of the evolutionary curves, with the temperature {\it rising} with expansion.

\section{Discussion}
\label{sec:D}

There are two immediate takeaways from our calculations of PBH evaporation-altered thermal histories. One of these is fairly obvious. The other is also expected, but has an unexpected twist that is rooted in how evaporating PBHs add entropy. The perhaps unexpected feature in this second issue is that matter domination in our scenarios can be surprisingly persistent in time for some PBH and initial entropy parameters. 

First, our calculations of entropy history, constrained to evolve to $s_0$, show that there is a degeneracy between the initial post-inflation entropy of the universe and the initial mass-energy fraction of the PBHs of a given mass. This is not a surprise, as a lower initial entropy means that more timelike heat flow will be required to get to $s_0$.

Second, our calculations demonstrate that there are a range of values in the $\alpha$ and $\beta_{100}$ parameter space that can lead to  matter domination over many e-folds in scale factor without any conflict with the {\it current bounds} on early gravitational radiation production or any current BBN-based bounds. Future improvement in BBN, CMB, and gravitational wave probes may extend the bounds on entropy history, or even reveal markers of transient matter domination.

The results shown in Fig.~\ref{fig:evol2e8} show values of $\alpha$ and $\beta_{100}$ where the QCD transition would occur in a matter-dominated regime and at entropy significantly lower than in the standard model. Lattice gauge calculations suggest that in a standard model early universe with entropy $s\sim {10}^{10}$ this transition occurs at a temperature $T \approx 150\,{\rm MeV}$ and is a cross over, not a first order phase transition. The QCD transition is where confinement of quarks and gluons and chiral symmetry breaking take place. During this transition, the strongly interacting component of the universe evolves from asymptotically free quarks and gluons to a soup of color singlet hadrons. Accordingly, the number of relativistic degrees of freedom decreases by nearly a factor of three. That decrease alters the pressure-scale factor evolution and has implications for the density contrast growth of fluctuations. For some models this is instrumental in fluctuation growth leading to black holes of interest as dark matter components \cite{Crawford1982,JedamzykNeumeyer,AffleckDine1985,CotnerKusenkoTakhistov2018}. In the alternate thermal histories shown in Fig.~\ref{fig:evol2e8}, fluctuation growth could take place during matter-dominated conditions. In matter domination, the scale factor-time-temperature relation would be different from that in the standard radiation-dominated model, with potential implications for the prospects for black hole formation at the QCD epoch and the PBH mass spectrum.

There are many open questions about the strongly interacting matter equation of state. We know that the QCD phase transition can be strongly first order at very low entropy, as in cold neutron star matter. There may be a critical point in entropy per baryon in the QCD phase diagram. Entropy higher than that at the critical point means the QCD phase transition is a cross over. 

That begs a question: How low could the entropy of the QCD phase transition be in the early universe? 
This is an important question because a first order QCD phase transition could lead to phase separation and associated bubble and relic \lq\lq quark nugget\rq\rq\ formation \cite{Witten,OlintoFaarhiAlcock,AlcockFullerMathews,FullerMathewsAlcock}. The latent heat of a first order event and phase separation would alter the entropy and scale factor evolution during the transition \cite{FullerMathewsAlcock}, again with potential implications for fluctuation growth and adverse BBN effects.  

Nearly all of the entropy evolution tracks labeled by $(\alpha, \beta)$ shown in Fig.~\ref{fig:evol2e8} for a PBH with mass $2\times{10}^8\,{\rm g}$ would have the QCD phase transition occurring in matter-dominated conditions and at significantly lower entropy than in standard model evolution. These conditions follow from Eqs.~\eqref{eq:TRH}, \eqref{eq:beta100rel} and \eqref{eq:alphaanalytic}. The QCD transition at $T_{\rm QCD}\approx150\,$MeV occurs before evaporation if $T_{\rm RH}<T_{\rm QCD}$, i.e., $M_i\gtrsim4\times10^{7}\,$g. It occurs during PBH domination if the PBH-to-radiation energy ratio, which grows as $a\propto g_{\star s}^{-1/3}/T$, exceeds unity by $T_{\rm QCD}$:
\begin{equation}
\frac{\beta_{100}}{1-\beta_{100}}\gtrsim\frac{T_{\rm QCD}}{T_i}\left(\frac{g_{\star s}(T_{\rm QCD})}{g_{\star s}(T_i)}\right)^{1/3}\approx10^{-3}.
\label{eq:QCDbeta}
\end{equation}
Because the entropy is injected near $t=\tau$, the entropy per baryon at the QCD transition is essentially the initial one, $s_{\rm QCD}\simeq\alpha\,s_{\rm tot,0}\approx1.15\times10^{10}\,\alpha$. Combining Eq.~\eqref{eq:QCDbeta} with Eq.~\eqref{eq:alphaanalytic}, a matter-dominated QCD transition requires
\begin{equation}
\alpha\lesssim\left[1+0.85\,\frac{T_{\rm QCD}}{T_{\rm RH}(M_i)}\left(\frac{g_{\star s}(T_{\rm QCD})}{g_{\star s}(T_i)}\right)^{1/3}\right]^{-1}
\approx\frac{T_{\rm RH}(M_i)}{T_{\rm RH}(M_i)+80\,{\rm MeV}},
\label{eq:QCDalpha}
\end{equation}
e.g., $\alpha\lesssim0.17$ for $M_i=2\times10^{8}\,$g. Fig.~\ref{fig:formation} shows constraint contours for $\alpha =s_i/s_{\rm tot, 0}$ in the PBH mass $M_i$, $\beta$ plane. The most stringent constraint claimed for low entropy QCD epoch scenarios stems from stochastic gravitational radiation contributions to the dark radiation energy density during BBN \cite{Domenech2021,DomenechLinSasaki2021}. This is the (red) short-dashed line in Fig.~\ref{fig:formation}. It shows that the allowed initial entropy ratio must be $\alpha\gtrsim5\times10^{-5}$--$2\times10^{-4}$, implying that the entropy in the QCD phase transition must be $s_{\rm QCD}\gtrsim6\times10^{5}\,k_{\rm B}$. This is well above the entropy (below the net baryon chemical potential $\mu_B$ at the expected temperature) expected for the QCD critical point. However, it is arguably within striking distance of conditions that can be probed in the low rapidity, central fireball regime of relativistic heavy ion collisions at LHC. 

It is interesting that some of our entropy evolution tracks could overlap conditions that in principle could be probed at LHC, where entropy per baryon might be several thousands \cite{UlrichSubramanianStockerGreiner1987,Ulrich}. By contrast, at RHIC/STAR the entropy per baryon is $\sim 300$, and at AGS even lower. A hint of critical point behavior has recently been reported by the STAR collaboration \cite{STAR}, but this is at $\mu_B \sim 700$~MeV,  corresponding to an entropy well below the limit given by the (red) short-dashed gravitational wave/BBN bound in Fig.~\ref{fig:formation}.  

But it may be premature to claim that we completely rule out a PBH evaporation-driven entropy history with a first order QCD phase transition. Granted, we do not know where the baryon number comes from and dilution is extreme in any of our scenarios with an entropy likely low enough to be beyond a QCD critical point. However, beyond standard model extensions of QCD can produce a first order transition and phase separation, even with the standard model entropy \cite{IpekTait}. Moreover, the key constraint in the above argument {\it against} $\alpha\lesssim5\times10^{-5}$ entropy evolution tracks has its origin in gravitational wave energy density (tantamount to dark radiation) and the consequently faster expansion rate during BBN that this causes. That gives cause for concern because BBN itself could be modified by PBH evaporation and even possibly by entropy fluctuations created by phase separation in a first order QCD phase transition \cite{inhomogeneousBBN}.   

As discussed in previous sections, BBN and relic neutrino diagnostics nevertheless offer the best way to constrain non-standard thermal evolution. It has long been recognized that the measured abundances of light nuclei synthesized in BBN could set a bound on PBHs~\cite{Carr2010,Carr2021,Auffinger2023}. The primordial 
deuterium abundance~\cite{Cooke2018,Mossa2020} and the CMB acoustic
peaks~\cite{Planck2018} each give a measure of the low temperature entropy per baryon, but both also place constraints on what happens in BBN. 

To be safe from any BBN constraint, the calculated evolution of entropy per baryon must result in the measured value $s_0$, well before the formation of deuterium at temperature $T \sim 100\,{\rm keV}$. In actuality, the entropy per baryon $s_0$ likely has to be in place much earlier, at higher temperature scale, to avoid affecting neutrino decoupling and charged-current weak interaction evolution \cite{BondFullerGrohsMeyer}. The combined events of neutrino decoupling and freeze-out from nuclear statistical equilibrium (NSE) are lengthy processes that span hundreds of Hubble times. The lower energy portion of the neutrino component begins to decouple at temperatures $T\sim 10\,{\rm MeV}$. Neutrino decoupling feeds back on the weak interaction history of the neutron-to-proton ratio. That, in turn, affects the downstream NSE non-equilibrium freeze-out of the strongly interacting nuclear component, i.e., light element BBN. The primordial helium abundance is a sensitive probe of the neutron-to-proton ratio at alpha particle formation at $T \approx 80\,{\rm keV}$ and that, in turn, can be sensitive to PBH evaporation-altered charged-current weak interaction history. Likewise, $N_{\rm eff}$, and $\sum m_\nu$ are sensitive to the densities and energy distribution functions of light relativistic particles, like neutrinos, and these can be altered by PBH evaporation-induced dilution.

Obviously, we can rule out calculated PBH evaporation-induced alterations of the primordial deuterium or helium abundances, or $N_{\rm eff}$ and $\sum m_\nu$ that result in values that are in conflict with existing observational data. Alterations may escape conflict with existing data, but run afoul of future higher precision bounds from, for example, Simons Observatory's future CMB data. The promise of neutrino decoupling and BBN calculations and CMB observations for deriving constraints on, or even tell tale signatures of non-standard physics operating in the extended neutrino decoupling and BBN epoch are discussed in Refs.~\cite{Grohsetal2016,BondFullerGrohsMeyer}. How these constraints could be augmented by future laboratory neutrino oscillation and neutrino-less double beta decay measurements is discussed in Refs.~\cite{Aranietal2026,BondFullerGrohsMeyer}.  

Our work and that of others shows how to extend these constraints to exotic thermal histories arising from populations of tiny PBHs, at least within the PBH mass window considered here and, of course, subject to the limitations of our calculations. The salient limitations of our calculations are twofold. 

First, we assume that PBH evaporation heat flow is instantly thermalized. That results in an underestimate of entropy production. Also, neglect of out-of-equilibrium  particle production in Hawking radiation in the neutrino decoupling and BBN regimes means that our calculations will miss potentially important nucleosynthesis effects from, for example, $\pi^\pm$ reset of the neutron-to-proton ratio to near unity in the vicinity of the evaporating PBHs \cite{Zeldovich1977}. 

Second, much of our study utilizes a mono-mass PBH mass distribution. This could be problematic for some $\alpha$ and $\beta_{100}$ parameter ranges, especially given the strong dependence on PBH mass of the evaporation-induced heat flow.
Had we considered a wider PBH mass range, including higher masses that lead to PBH evaporation during the extended neutrino decoupling epoch, we would further alter BBN and potential CMB observables like $N_{\rm eff}$ and $\sum m_\nu$ beyond the changes found in the mono-mass cases. 

To address these issues we have repeated our calculations using a lognormal PBH mass distribution. The results and an associated discussion are presented in Appendix~\ref{app:poly}. 
With this lognormal PBH mass distribution, we found that any entropy evolution constraints obtained with a single, delta function PBH mass distribution actually {\it tighten} at fixed central PBH mass. This is because the heavy and long-lived PBH mass tail of the distributed mass spectrum results in a later injection of entropy into a colder plasma. Tantalizingly, the distributed mass distributions may evade current bounds yet produce features that future probes might rule out or detect. For example, at fixed $\alpha$ our calculations show a longer transient PBH matter-dominated phase than in the monochromatic case, while remaining compatible with the measured $s_0$, leading to distinct gravitational wave signatures for this case.  

Hawking evaporation is a gravitational phenomenon, agnostic as to most micro-physical properties of particle, save their rest masses. Consequently, PBH Hawking radiation produces every non-standard species lighter than $T_{\rm H}$. This includes gravitons and any BSM dark matter particle candidates. PBH evaporation therefore deposits what in principle is a calculable dark radiation component \--- we just would need to know the interaction strength and particle mass spectrum in any dark sector or sectors. This is typically expressed as a contribution to $N_{\rm eff}$~\cite{HooperKrnjaicMcDermott2019}. Production of non-coupled dark sector particles would also directly influence the Standard Model sector entropy contribution of the PBHs.  As discussed above, the contours in our plots reflect an assumption that all particles produced via Hawking evaporation thermalize with the Standard Model plasma. If a sizable share of the Hawking radiation is carried off by gravitons, or by dark-sector states that never thermalize with the Standard Model plasma, only that fraction which does thermalize contributes to the entropy per baryon, $s_0$, as inferred by BBN and the CMB. The timelike heat flow injection of entropy is then correspondingly reduced at fixed $(M_i,\beta_{100})$. The bounds we discuss here would weaken accordingly.   

Gravitational radiation arising from these tiny PBHs, and the way this can feed into neutrino decoupling and BBN issues, may be a promising avenue for constraint or discovery. Gravitational waves may make the matter-dominated epochs (quantified by $\Delta N_{\rm MD}$ in the figures presented in the last section) observable in principle. Poisson fluctuations in the discrete PBH spatial distribution could source a stochastic gravitational wave background. The number of PBHs in any given volume fluctuates by roughly the square root of its average value. These fluctuations are of little consequence so long as radiation dominates the mass-energy density. However, when the PBH rest mass comes to dominate, fluctuations in the PBH density turn into fluctuations in the total mass-energy density, and hence in the spacetime curvature. Such density perturbations do not generate gravitational waves at linear order. They generate second order gravitational waves, where pairs of perturbations act together as a source, since the Einstein field equations are nonlinear and terms quadratic in the density perturbation produce gravitational waves~\cite{Baumann2007,Ananda2007}. Because these sources are spread throughout the universe and are uncorrelated with one another, the result is a stochastic background rather than a signal from discrete events. This could be amplified by the sudden return to radiation domination at PBH evaporation~\cite{Papanikolaou2021,Inomata2019,DomenechLinSasaki2021,Domenech2021,Gouttenoire2026}. This gravitational radiation would have a characteristic frequency set by the evaporation time. Once produced, these gravitational waves do not thermalize, but rather redshift like any other decoupled relativistic component and add to the radiation energy density measured through $N_{\rm eff}$. 

Furthermore, the gravitational wave energy density relative to that of the photons is then limited by~\cite{CapriniFigueroa2018}
\begin{equation}
    \Omega_{\rm GW}^{N_{\rm eff}}\equiv\frac{\rho_{\rm GW}}{\rho_\gamma}
\le\frac{7}{8}\left(\frac{4}{11}\right)^{4/3}\Delta N_{\rm eff},
\label{eq:OmegaNeff}
\end{equation}
where $\Delta N_{\rm eff}\equiv N_{\rm eff}-3.044$ is the excess over the standard model value of the effective number of relativistic species, defined through the radiation energy density $\rho_{\rm rad}=\rho_\gamma\left[1+\frac{7}{8}\left(\frac{4}{11}\right)^{4/3}N_{\rm eff}\right]$. The Planck limit, $\Delta N_{\rm eff}\lesssim0.2$~\cite{Planck2018}, gives $\Omega_{\rm GW,Planck}^{N_{\rm eff}}\le0.05$, while the anticipated Simons Observatory sensitivity, $\sigma(N_{\rm eff})=0.045$~\cite{SOELAT2025}, would give $\Omega_{\rm GW,SO}^{N_{\rm eff}}\le0.01$. Because the peak gravitational wave energy fraction is a steep function of the formation-epoch PBH fraction, $\Omega_{\rm GW}^{\rm peak}\propto\beta^{16/3}M_i^{34/9}$, the limit in Eq.~(\ref{eq:OmegaNeff}) translates into~\cite{DomenechLinSasaki2021}
\begin{equation}
\beta\lesssim 3.7\times10^{-9}\left(\frac{\Delta N_{\rm eff}}{0.2}\right)^{3/16}
\left(\frac{M_i}{10^{7}\,{\rm g}}\right)^{-17/24}
\label{eq:betaGW}
\end{equation}
for PBHs formed with the full horizon mass. The same fluctuations underlie the bounds overlaid in Fig.~\ref{fig:formation}, so the entropy constraint and the induced gravitational-wave signal are interconnected probes of the same parameter space.

As discussed above, the number density of the PBHs we consider can be very large. That raises the specter of peculiar PBH speeds relative to the mean Hubble flow and associated non-uniform density and velocity fields. On the gravitational-wave issues, neither of the two bounds we overlay in the figures of the last sections treats the formation of PBH gravitationally bound pairs and subsequent  inspirals. Both Papanikolaou et al.~\cite{Papanikolaou2021} and Dom\`enech, Lin and Sasaki~\cite{DomenechLinSasaki2021} compute second-order GWs induced by Poisson fluctuations of the PBH gas, with the former explicitly setting mergers aside as a separate effect, and the latter leaving aside as beyond their scope estimates of nonlinear contributions from the large PBH density contrast. We do not know how many gravitationally bound PBH binaries would form. Mergers  may occur, but the rest frame gravitational wave frequencies of these in-spiral events are $\nu \propto 1/M_{\rm PBH} \sim {10}^{28}\,{\rm Hz}$ and if they merge at $T = 100$~GeV are $\sim {10}^{13}\,{\rm Hz}$ at the current epoch, likely too high to be directly detectable~\cite{ZagoracEastherPadmanabhan2019}. Interestingly, however, merged PBHs remnants live roughly eight times longer than the single, constituent PBHs. As a consequence, at the $5\times10^{8}\,{\rm g}$ PBH mass edge of our study, about $10^{-3}$ of the PBH mass would evaporate at $1$--$2\,{\rm MeV}$ rather than $5$~MeV. This lower evaporation temperature puts these events near the neutrino decoupling regime. That again raises the possibility of BBN \lq\lq fingerprints\rq\rq\ of a PBH-affected early universe.

\section{Conclusion}
\label{sec:C}

The thermal history of the early universe at temperatures above the neutrino decoupling and BBN scale $T \sim 1\,{\rm MeV}$ is largely unknown. There are many cogent ideas on what might have happened, chief among these being a high temperature scale inflationary epoch or epochs. Observational cosmology, large scale structure considerations, and CMB observations strongly support this. However, that leaves much territory between an unknown inflation re-heat temperature and the low temperature regimes where the entropy per baryon is measured. Low re-heat inflation (see for example Refs.~\cite{Gelminietal2004,RehagenGelmini2015}), out-of-equilibrium particle decay (see for example Refs.~\cite{Patwardhan2015,FKK}) and PBH evaporation all could be sources of timelike heat flow and entropy. In this work we have explored how very tiny PBHs that evaporate away, and so cannot be a dark matter component, nevertheless could play havoc with cherished notions of the expansion history of the early universe.    

Our study has focused on the entropy injected by PBH Hawking evaporation over a $5\times10^5\,{\rm g}$ -- $5\times10^8\,{\rm g}$ initial PBH mass window. We picked this range to examine the effects of complete PBH evaporation occurring between electroweak symmetry breaking and the neutrino decoupling and BBN eras. Though by no means exhaustive, our calculations do point to promising avenues for further investigation. These might yield new possibilities for constraints, especially given anticipated higher precision CMB data and gravitational wave probes. The hope is that we will be able to go well beyond the simple, but fundamental \lq\lq sanity check\rq\rq\ constraint of Zel'dovich--Starobinskii 
\cite{Zeldovich1976,CarrGilbertLidsey1994} shown in Fig.~\ref{fig:formation}. Current induced gravitational wave bounds only require $\alpha\gtrsim5\times10^{-5}$--$2\times10^{-4}$ across this mass window, allowing PBH evaporation to raise the entropy by a factor of up to $\sim2\times10^{4}$, and for $M_i\gtrsim4\times10^{7}\,$g the QCD transition could occur during PBH domination at an entropy per baryon as low as $\sim6\times10^{5}\,k_{\rm B}$.

The key conclusion from this study is that the entropy history of the early universe could be quite different from that in the usually-assumed inflation paradigm where the bulk of the currently-observed entropy is generated by inflaton decay at a very high temperature scale and very little entropy is generated thereafter. Perhaps disturbingly, our study suggests that the non-standard entropy histories we calculate could be difficult to distinguish from the standard one. Or, perhaps our late-entropy generation scenarios could be easy to rule out {\it if} we knew, for example, the epoch at which the net baryon number was created and in what quantity relative to photons. This is because entropy generation also causes dilution. Too much baryon number density dilution in a scenario where the baryon-generating process was hard pressed to begin with in creating the correct baryon-to-photon ratio is obviously problematic. A similar argument can be made for some dark matter candidate production scenarios.  But we know neither the origin of the baryon number nor the source or sources of dark matter.

Nevertheless, there may be other means of constraint, where entropy history is entwined with microphysics. Altering the thermal history and time-temperature-scale factor relationship of the early universe during the electroweak, QCD, or neutrino decoupling epochs {\it might} have consequences, maybe even observable or constrainable ones. That is an alluring prospect, especially given the anticipated improvement in the reach and precision of cosmological probes. These include high precision determinations of the primordial abundances of the light elements, next generation CMB observation-derived relic neutrino measures like $N_{\rm eff}$ and $\sum m_\nu$, and gravitational wave detection. 
In the end, our calculations provide a framework that might aid in vetting ideas about the physics operating in the very early universe.  

\begin{acknowledgments}
We thank Juan Maldacena for insightful suggestions on entropy in the early universe. We thank J.~R.~Bond, E.~Grohs, and J.~Meyers for discussions and for being fellow champions of an entropic outlook on the cosmos. We also thank Brian Keating and Kam Arnold for their valuable insights on the next generation CMB experiments. This work was supported in part by National Science Foundation (NSF) Grants  No.~PHY-2209578 and No.~PHY-2515110 at UCSD, DOE Grant DE-FG02-87ER40328 at UMN, and the {\it Network for Neutrinos, Nuclear Astrophysics, and Symmetries} (N3AS) NSF Physics Frontier Center, NSF Grant No.~PHY-2020275, the Heising-Simons Foundation (2017-228), and the UC San Diego Academic Senate. We acknowledge computational resources and support provided by the National Research Platform (NRP). Claude Opus 5.5 was utilized for latex editing, proofreading, code debugging, and styling the figures. All scientific analyses, calculations, and conclusions were independently conducted and verified by the authors.
\end{acknowledgments}

\appendix

\section{Extended (lognormal) PBH mass functions}\label{app:poly}

In this Appendix we discuss a more realistic PBH mass spectrum. We repeat the PBH  evaporation-driven timelike heat flow calculations, but now for a two-parameter PBH mass distribution, instead of the monochromatic PBH mass case presented in the above sections. Define the
initial energy fraction per logarithmic mass interval,
\begin{equation*}
\frac{d\rho_{{\rm PBH},i}}{d\ln M}\equiv\rho_{{\rm PBH},i}\,\psi(M),\qquad
\int d\ln M\,\psi(M)=1,\qquad
\frac{dn_{{\rm PBH},i}}{d\ln M}=\frac{\rho_{{\rm PBH},i}}{M}\,\psi(M),
\end{equation*}
with $\rho_{{\rm PBH},i}=\beta_{100}\,\rho_{{\rm tot},i}$. Each logarithmic bin
evolves as its own monochromatic species through Eq.~\eqref{eq:tau}, each with
$n\propto a^{-3}$, coupled only through the shared
radiation, temperature, and scale-factor equations, and contributes
\begin{equation*}
\rho_{\rm PBH}(t)=\Big(\frac{a_i}{a}\Big)^{3}\!\!\int\! d\ln M_i\,
\frac{dn_{{\rm PBH},i}}{d\ln M_i}\,M(t;M_i),\quad
Q(t)=\Big(\frac{a_i}{a}\Big)^{3}\!\!\int\! d\ln M_i\,
\frac{dn_{{\rm PBH},i}}{d\ln M_i}\,\frac{K}{M^2(t;M_i)} .
\end{equation*}
Bins with PBHs that have already evaporated by $T_i$ are dropped. We use 
the lognormal distribution~\cite{CarrKuhnelSandstad2016,Bellomo2018}
\begin{equation}
\psi(M)=\frac{1}{\sqrt{2\pi}\,\sigma}\exp\!\left[-\frac{\ln^2(M/M_c)}{2\sigma^2}\right],
\qquad\sigma\in\{0.5,1.0,2.0\}.
\label{eq:lognormal}
\end{equation}
With this PBH mass distribution the entropy growth, $s_f/s_i$, depends on $(M_c,\sigma,\beta_{100})$, and the evolution of entropy is again given by
Eqs.~\eqref{eq:entropy}--\eqref{eq:fdef}, just as in the monochromatic PBH mass case.

\begin{figure}[!htb]
\centering
\includegraphics[width=0.75\textwidth,keepaspectratio]{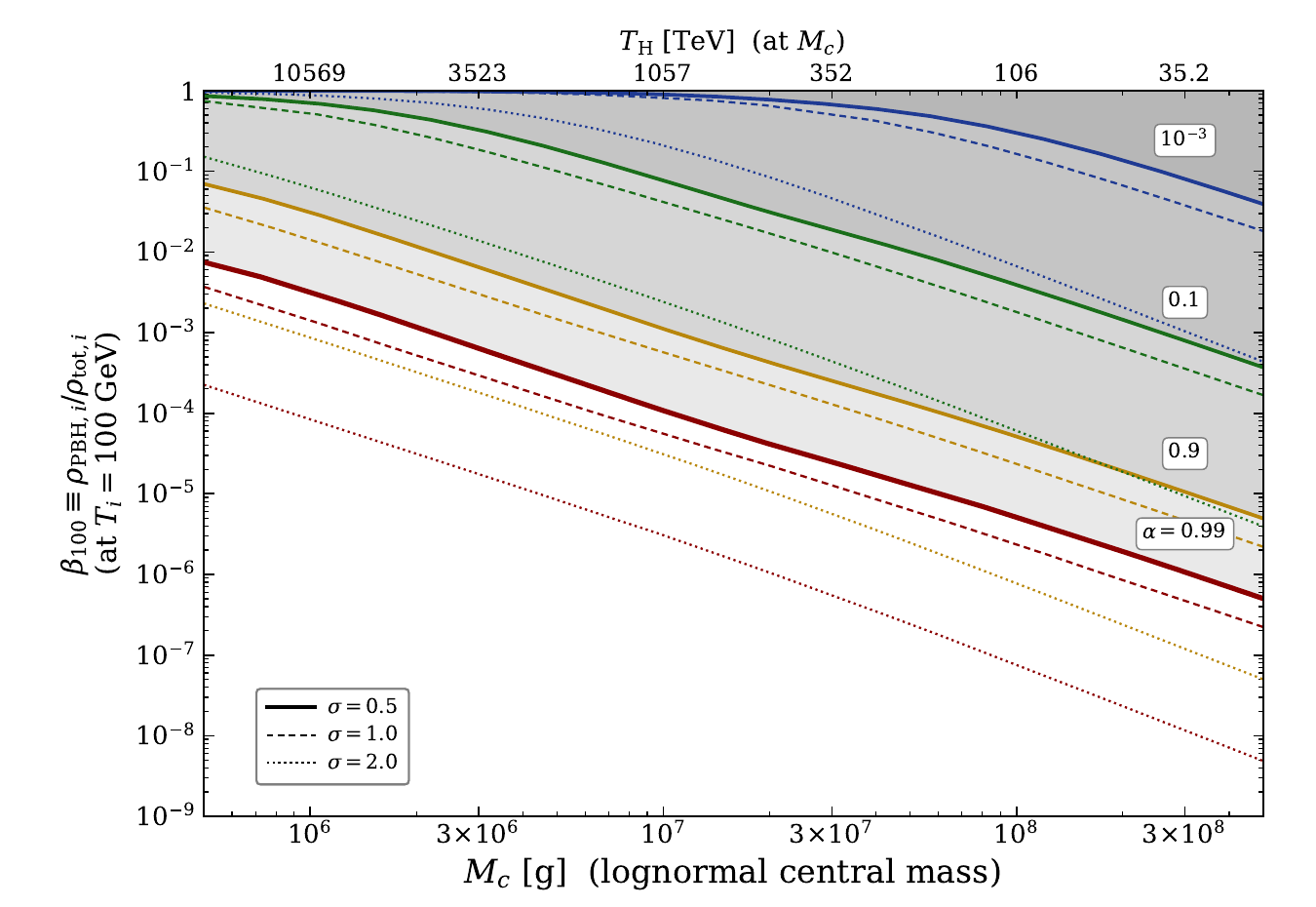}
\caption{As Fig.~\ref{fig:dilution}, for lognormal mass functions: $\beta_{100}$
versus the central mass $M_c$, with solid/dashed/dotted curves for
$\sigma=0.5/1.0/2.0$.}
\label{fig:dilution_poly}
\end{figure}

\begin{figure}[!htb]
\centering
\includegraphics[width=0.75\textwidth,keepaspectratio]{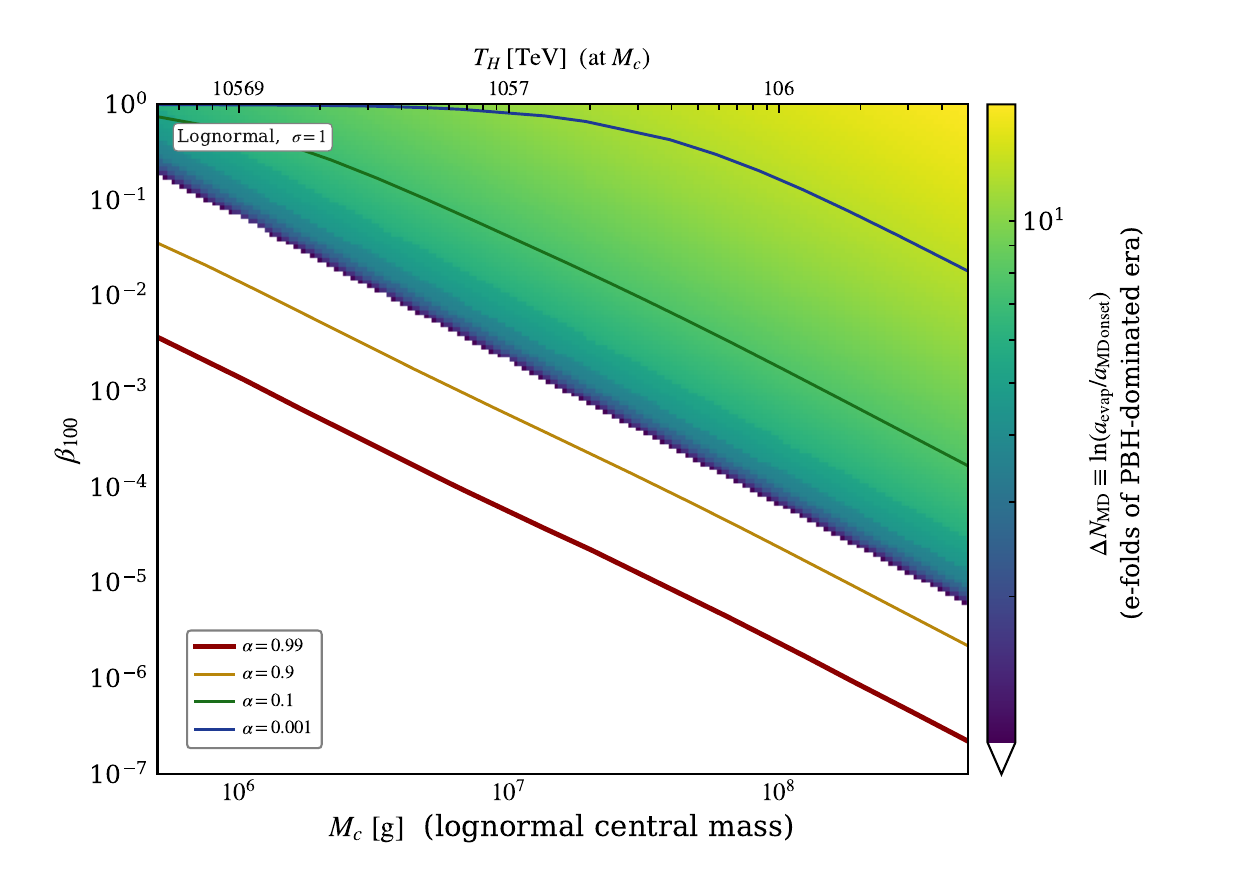}
\caption{As Fig.~\ref{fig:nmd}, for a lognormal mass function with $\sigma=1$, over
$(M_c,\beta_{100})$.}
\label{fig:nmd_poly}
\end{figure}

Fig.~\ref{fig:dilution_poly} shows the polychromatic PBH mass contour family versus the central mass $M_c$ for the three chosen widths. Broadening the initial PBH mass function tightens the constraint at fixed $M_c$. The heavy, long-lived PBH mass tail has the effect of injecting entropy late, at relatively lower temperatures. In turn, this behavior amplifies the entropy growth more than a monochromatic population at $M_c$ would. Fig.~\ref{fig:nmd_poly} maps the matter-domination duration for $\sigma=1$. At fixed $\beta_{100}$, broadening lengthens the matter-dominated phase, since the heavy, long-lived tail keeps the PBHs dominant after the bulk of the population has evaporated.

\bibliographystyle{JHEP}
\bibliography{biblio}

\end{document}